# Cable Degradation Estimation and Remaining Useful Life Prediction for Distribution Networks with High EV Penetration

Jesus Silva-Rodriguez, Elias Raffoul, Linhan Fang, John D. Wright, Rida Fatima, Gregory J. Boyle, Karim Mohamed, Jhonny Di Girolamo, Eric Easton, and Xingpeng Li

***Abstract*—There has been a drastic increase in electric vehicle (EV) adoption in recent years, a trend that is expected to continue in the future. This increase in EV adoption is expected to distort traditional load profiles, leading to higher load peaks and prolonged overload of the existing power system infrastructure, especially distribution lines, due to their limited power transfer capacity. This paper addresses the challenge of fast-growing EVs by projecting future load scenarios based on different levels of EV adoption and charging schedules, followed by a thermal analysis of underground power distribution cables under these higher loadings. The analysis in this paper uses real distribution network and metering data, from CenterPoint Energy that serves the greater Houston area, to estimate the direct impacts of increased EV charging load on cable thermal degradation and predict cable failure probabilities. The results indicate that single-phase laterals branching out of distribution feeders are not expected to be greatly impacted due to their relatively low number of customers each serves, while the main three-phase distribution feeders, on the other hand, are expected to suffer from a substantial lifetime reduction due to higher adoption of EVs in their service area.**

## I. INTRODUCTION

In an effort to reduce global carbon emissions and increase energy efficiency, the adoption of electric vehicles (EVs) has become a key strategy, driven by government policies, public support, and advancements in technology [1]. This transition is accelerating, with global EV sales growing exponentially, from just over 1 million units in 2017 to approximately 16 million units in 2024 [2]. As EV adoption gains momentum, a recent report by the National Renewable Energy Laboratory (NREL) projects that there will be 33 million light-duty EVs on U.S. roads by 2030 [3], making the impact of their charging loads a critical concern for power system stability and planning.

The rapid growth in EV deployment presents significant technical challenges to electricity distribution networks [4]. For instance, a 6.2% adoption rate of light-duty EVs can increase the peak load on a residential feeder by 16.2% by 2035, while a 50% fleet electrification can cause a commercial feeder's peak load to surge by 105.6% [5]. This increasing demand is projected to require a doubling of the current U.S. generation capacity by 2050 to accommodate the full electrification of transportation [6]. Furthermore, EV charging is characterized as a dynamic load, where large-scale and uncoordinated charging can induce significant fluctuations in grid load, thereby compromising frequency stability and increasing power losses [7]. The long-term operational integrity of distribution networks is also challenged by EV charging, as increased loads can lead to thermal limit violations and accelerated degradation of power cables and other components [8].

For distribution networks, especially for those employing underground distribution cables in urban and suburban areas, reliable operation depends heavily on the integrity and longevity of their cable infrastructure. Cross-linked polyethylene (XLPE) and other polymer-based insulations, such as tree-retardant cross-linked polyethylene (TRXLP), dominate medium- and high-voltage underground networks. However, their performance is critically influenced by thermal stress. Prolonged exposure to elevated temperatures accelerates insulation aging, reduces dielectric strength, and ultimately shortens the cable’s service life. Studies of accelerated thermal aging under controlled conditions have demonstrated that even modest increases in average temperature above design thresholds can substantially reduce cable lifetime, underscoring the sensitivity of cable durability to thermal environment [9]. These degradation mechanisms manifest through both physical changes in thermophysical properties, and chemical processes such as oxidation and cross-link breakdown [10]-[12].

Temperature physically degrades cross-linked polyethylene insulators by initiating thermal-oxidative reactions that materially impact the insulator’s structural composition [9]. Moreover, prolonged high temperatures can physically destroy the polymer’s crystalline regions, inducing structural defects such as micro-voids [10]. Ultimately, these physical alterations to the insulating material can lead to a marked decline in critical thermophysical properties, notably a sharp drop in both thermal diffusivity and thermal conductivity [11], in addition to permanent increases in the conductor’s resistivity due to high temperatures as well [12].

While thermal stress is the main mechanism directly influenced by cable loading, and hence, the main degradation mechanism directly affected by increased EV charging load, there are other important degradation factors that can contribute to a reduced cable lifespan aside from thermal degradation. Such degradation factors can be for example electrical and mechanical stressors such as electrical treeing and vibrations or abrasions [13]. However, despite the multi-factorial nature of cable degradation, thermal stress is still regarded as the primary driver of overall cable insulation aging and the most critical determinant of failure probability [13], especially in an

Jesus Silva-Rodriguez, Elias Raffoul, Linhan Fang, Rida Fatima, and Xingpeng Li* are with the Department of Electrical and Computer Engineering, University of Houston, Houston, TX, 77204, USA; and John D. Wright, Gregory J. Boyle, Karim Mohamed, Jhonny Di Girolamo, and Eric Easton are with CenterPoint Energy, Houston, TX, 77002, USA. (*Corresponding author e-mail: xli83@central.uh.edu).

underground environment where cables are unaffected by ultraviolet radiation, moisture is independent of increased current loading, and electric field would remain constant as voltage levels are normally kept around nominal values. Moreover, TRXLP cables are manufactured based on XLPE, but improving upon its durability by adding water retardant additive that prevents the formation of water trees within the insulation. This additive in turn helps preserve the insulator’s dielectric strength, further mitigating degradation due to electric field strength [14].

Moreover, the cable degradation due to thermal stress in this paper was studied from a steady-state standpoint, considering 15-min intervals in a multi-year load projection profile. However, it is important to recognize that residual harmonics from the EV charger power electronic interfaces may impose additional thermal stress on the distribution cables. However, this is expected to contribute only a fraction of what the steady-state current would to the overall degradation because 1) even in the case of serious harmonic distortion, the cable ampacity is not expected to drop more than 12%, and 2) harmonic distortion should be kept at a minimum thanks to power factor correction implemented on the EV chargers for power quality [15].

To predict and mitigate failures due to thermal-induced degradation, extensive modeling of heat transfer in underground cables has been investigated. Many analytical and numerical studies have captured heat conduction and dissipation through cable layers, ducts, and soils, while considering different ambient conditions and installation geometries [16]-[17]. Meanwhile, empirical field studies have emphasized the strong relation between ambient temperature and underground temperature [18], offering practical data for boundary condition estimation in thermal calculations used to estimate conductor temperature of underground cables. In the context of this paper, underground temperature refers to the soil temperature directly in contact with the underground cable duct banks, making a distinction with the ground surface temperature, which is the boundary condition between ambient and ground.

Beyond heat transfer, the role of material interfaces and semiconductive shielding layers has been shown to significantly affect local electric-thermal stress and degradation [19]. As cables are increasingly operated closer to their thermal limits to accommodate higher network demands, these coupled electrical and thermal processes must be integrated into comprehensive models. Some emerging studies on network reliability have proposed health-index frameworks aimed at connecting laboratory-derived electro-thermal lifetime models with field data to enable utilities to predict failure probabilities and plan asset replacements more effectively [20], [21]. There have been some data-driven techniques as well that leverage online monitoring of cable current and temperature to forecast degradation trajectories in real time [22]. However, these resources are not always available to all utilities and service areas. As such, other statistical methods can be used instead, such as the Arrhenius-Weibull model for lifetime estimation and failure probability of components affected by thermal degradation. This Arrhenius-Weibull method has been extensively applied in the literature [9]-[11], [23], providing ample evidence of its practical applicability in the subject of cable thermal degradation. This method carefully treats uncertainty and provides a practical protocol that electric utilities can replicate and utilize for proactive cable replacement planning.

Therefore, effective cable asset management requires both robust physical models of thermal degradation and realistic environmental heat-transfer representations for effective network planning to reliably accommodate the imminent increase in EV charging load that is projected for future years. This paper builds on this foundation by presenting a case scenario, which uses real substation, cable, and load data, from CenterPoint Energy (CNP) that serves over 2.8 million metered customers in the Greater Houston region, to (i) first analyze current EV adoption numbers and trends, and then (ii) leverage this prediction along with EV charging patterns to estimate a worst-case scenario of eventual maximum EV adoption in the future. The predicted EV adoption and charging load provide the electric load profile needed to estimate cable heating using different thermal models for single-phase lateral scenarios as well as three-phase main distribution feeder scenarios.

The main objective of this paper is to estimate cable lifespan using the Arrhenius-Weibull statistical model. This model yields quantifiable cable lifetime as a function of conductor temperature. Therefore, conductor temperature must be obtained, and in this paper, this is achieved with thermal models that relate surrounding underground temperature and electrical current loading to conductor temperature. Underground temperature is in turn estimated based on historical data on ambient temperature from the NLDAS database [24], along with the relations presented in [18], and electrical current is obtained from historical load data on the substation from this paper’s case scenario, provided by CNP. This temperature and load data, in combination with EV adoption prediction numbers, is also used to predict what future temperature and load data will be. Fig. 1 shows a relational flowchart diagram showing the inputs and outputs of each model, and how the outputs of each model serve to provide the inputs of the next, ultimately providing conductor temperature data for the Arrhenius-Weibull model to estimate cable lifespans. It is also important to note that, in the scope of this study, thermal stress was the only degradation mechanism considered when deriving the statistical model for quantifiable lifetime, using the Arrhenius-Weibull model, which is a direct function of conductor operating temperature. Future research should be pursued to expand the model to incorporate other electrical, chemical, and mechanical stressors.

The results of this paper suggest that major degradation can occur in main distribution feeders if EVs are widely adopted in their service areas, as cumulative EV charging load can substantially increase peak and average load in a localized area with EV charging in similar patterns. This would cause the cable lifespan to be shortened by almost 13 years, prompting sooner cable replacements if further circuit and substation reconfigurations are not carried out to alleviate the increased load in individual feeders.

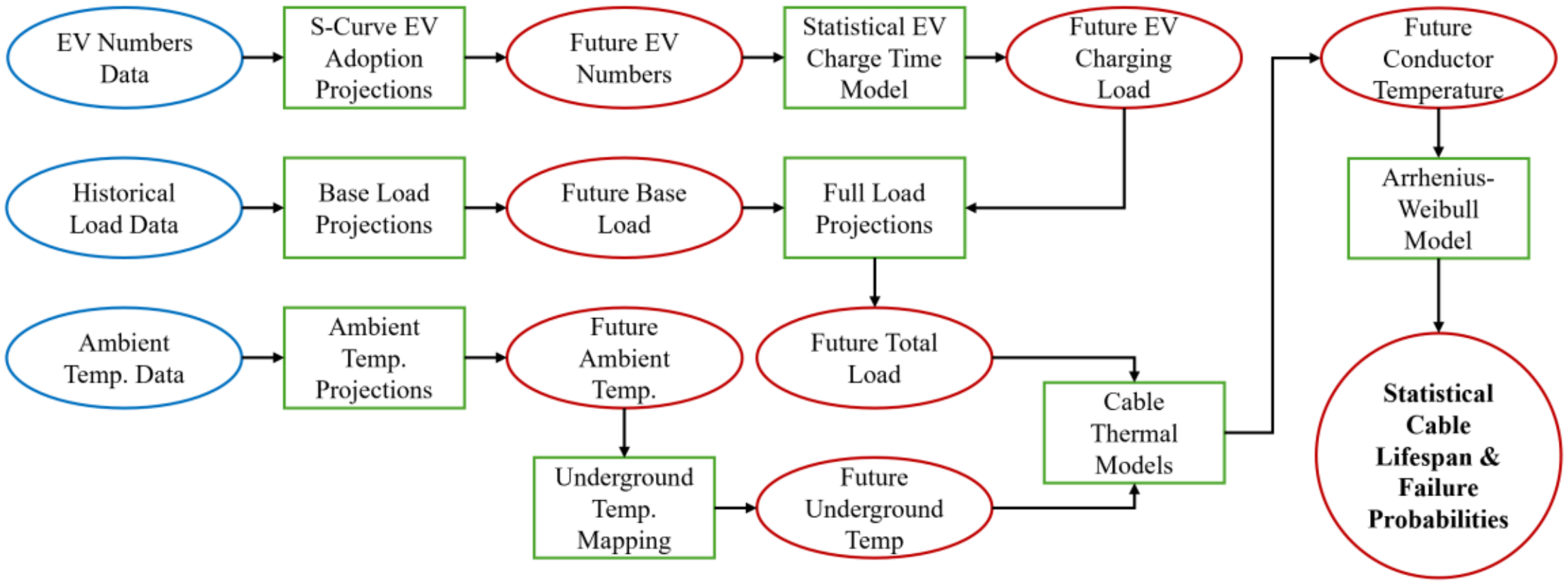

Fig. 1: Relation between input data and outputs of each intermediate model with the Arrhenius-Weibull model for cable lifespan and failure probability.

## II. FUTURE LOAD PROJECTIONS

Traditional load forecasting predicts base load increases following particular trends based on well-established load increase patterns in previous years. However, the introduction and rapid adoption of EVs have begun to distort the normal load profiles, causing additional system uncertainty. Therefore, the direct introduction of EV charging in residential areas needs to be considered. To do this, this paper leverages the data on registered EVs in a distribution feeder as well as potential charging patterns to isolate the portion of the load that corresponds to EV charging and the portion that corresponds to traditional base load. In this manner, base load can be projected following traditional trends, and the EV charging load can be projected separately following EV adoption trends in the area.

### *A. EV Adoption Trends*

Data on EV numbers is currently limited. The Dallas-Fort Worth Clean Cities Coalition (DFWCC), for example, offers data on EV numbers for the entire state of Texas dating since September 2021, divided down to the zip code level [25]. Therefore, only four years of data are publicly available. Similarly, CNP was also able to provide only four years of EV data for the zip code area where the case study substation is located within the greater Houston area, which indicates EV numbers for the years 2020 to 2023.

Working with only four datapoints, it is difficult to formulate an appropriate regression that can be used to estimate past and future EV numbers. However, an appropriate projection can be made using an S-curve analysis, as this is a trend often followed by emerging technologies, and was in fact the case when the internal combustion engine vehicle was first adopted [26].

An S-curve projection essentially utilizes the sigmoid logistic function defined by the formula in (1) [27], where, in our case, $E_N$ represents the number of EVs at year $t$, $K$ represents the market saturation level, in other words, the maximum number of EVs in the area, $r$ represents the adoption growth rate, and $t_0$ is an inflection point, which is the year at which the adoption rate is the highest.

$$E_N = \frac{K}{1 + e^{-r(t-t_0)}} \tag{1}$$

Fig. 2 shows the EV numbers estimated by an S-curve projection using the data available from DFWCC for the greater Houston area for the years 2021 to 2024 [25], and the CNP data for the area of the substation’s case scenario in question, available for the years 2020 to 2023. This S-curve projection is able to fit the four data points with great accuracy, as seen in TABLE I, as well as perform an appropriate projection for past and future EV numbers that plateau at zero and at an expected market saturation point.

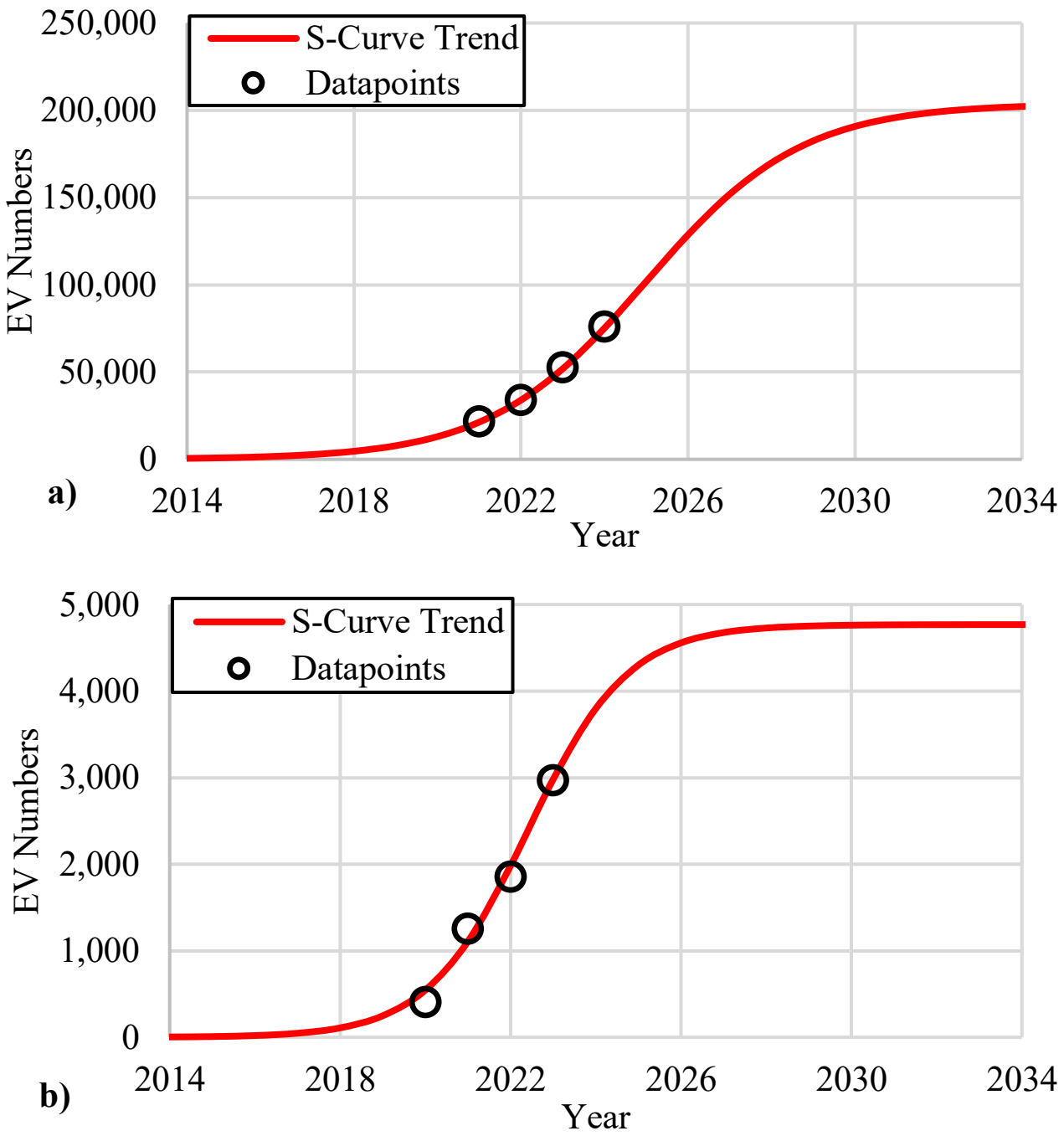

Fig. 2: S-curve projection of EV numbers for a) the greater Houston area and b) the zip code area for the case scenario substation.

TABLE I: Error metrics for S-curve projection through years of given data.

| Error Metric | Greater Houston Area | Case Scenario’s Zip Code Area |
| --- | --- | --- |
| nRMSE | 0.0171 | 0.0733 |
| $R^2$ | 0.9999 | 0.9849 |

While there is current data for the localized zip code area where the 34.5 kV case scenario substation is located, there is no historical data for EVs served only by the feeders of that substation. Nonetheless, CNP has present-day data on the current number of registered EV meters as well as the total number of service meters. Thus, in order to consider a worst-case scenario in which all customers eventually own an EV, the saturation level can be set to the total number of meters, and past numbers of EVs can be estimated for previous years with the trend of Fig. 2 to obtain an entirely new S-curve projection for a more localized estimation down to the feeder level.

## *B. EV Charging Load*

### *1) Starting and Ending EV Charge Times*

The CNP data on individual customer meters reports their “net load” demand. Therefore, it also captures potential behind-the-meter generation such as rooftop solar. Analysis of the load data for service meters with and without registered EVs, referred to as EV meters and non-EV meters, respectively, reveals that the average power demand of single meters with and without EV chargers is comparable during midday hours. However, in the evening to late-night hours, there is a noticeable peak that arises due to the behavior of EV charging. This can be seen in Fig. 3, which shows the average daily load profile for individual customers for the years 2022 and 2023. Looking at the difference between the overall average of meters with and without EVs reveals that the minimum difference is -0.204 kW and the maximum difference is 2.713 kW. This is reflected in Fig. 4, which also shows a horizontal dashed line at the average difference of 1.024 kW.

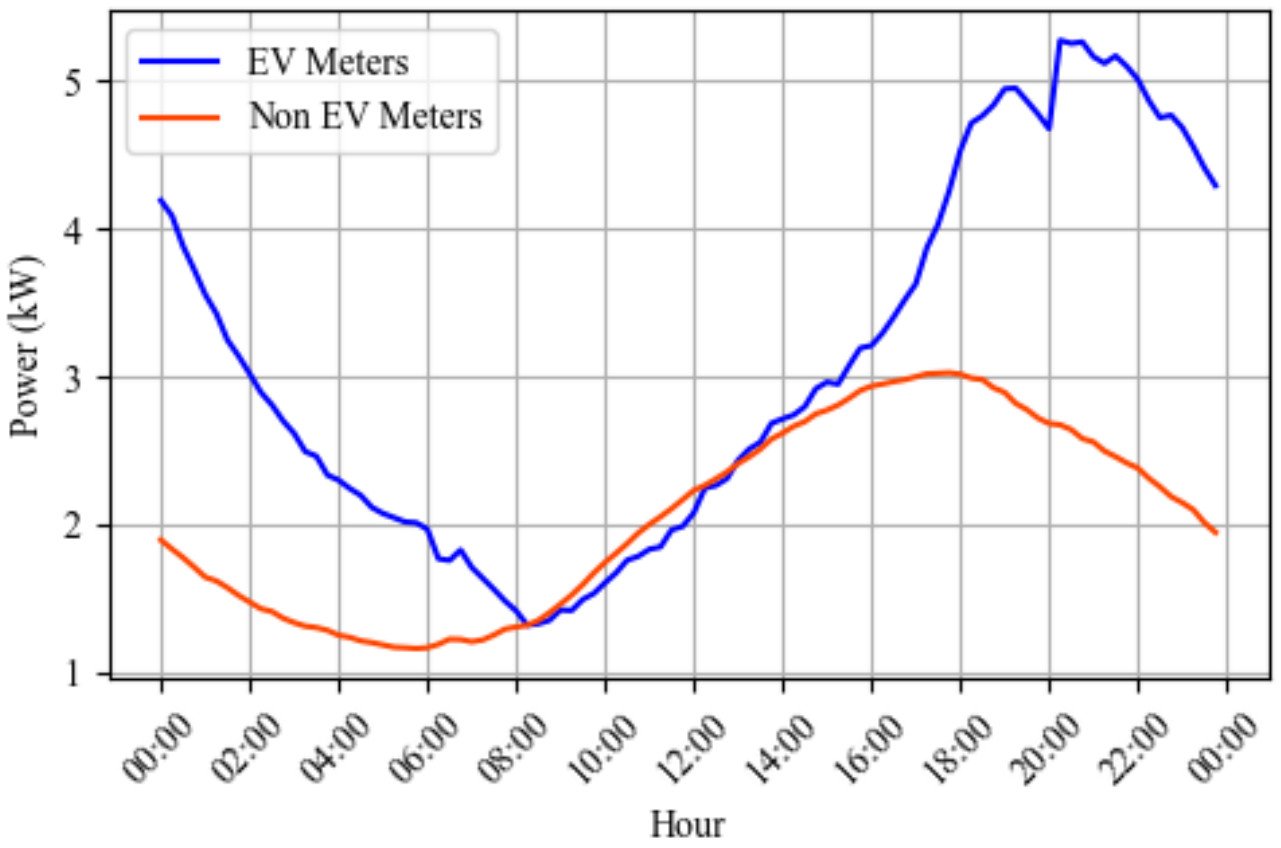

Fig. 3: Daily average load for customers with and without EV chargers.

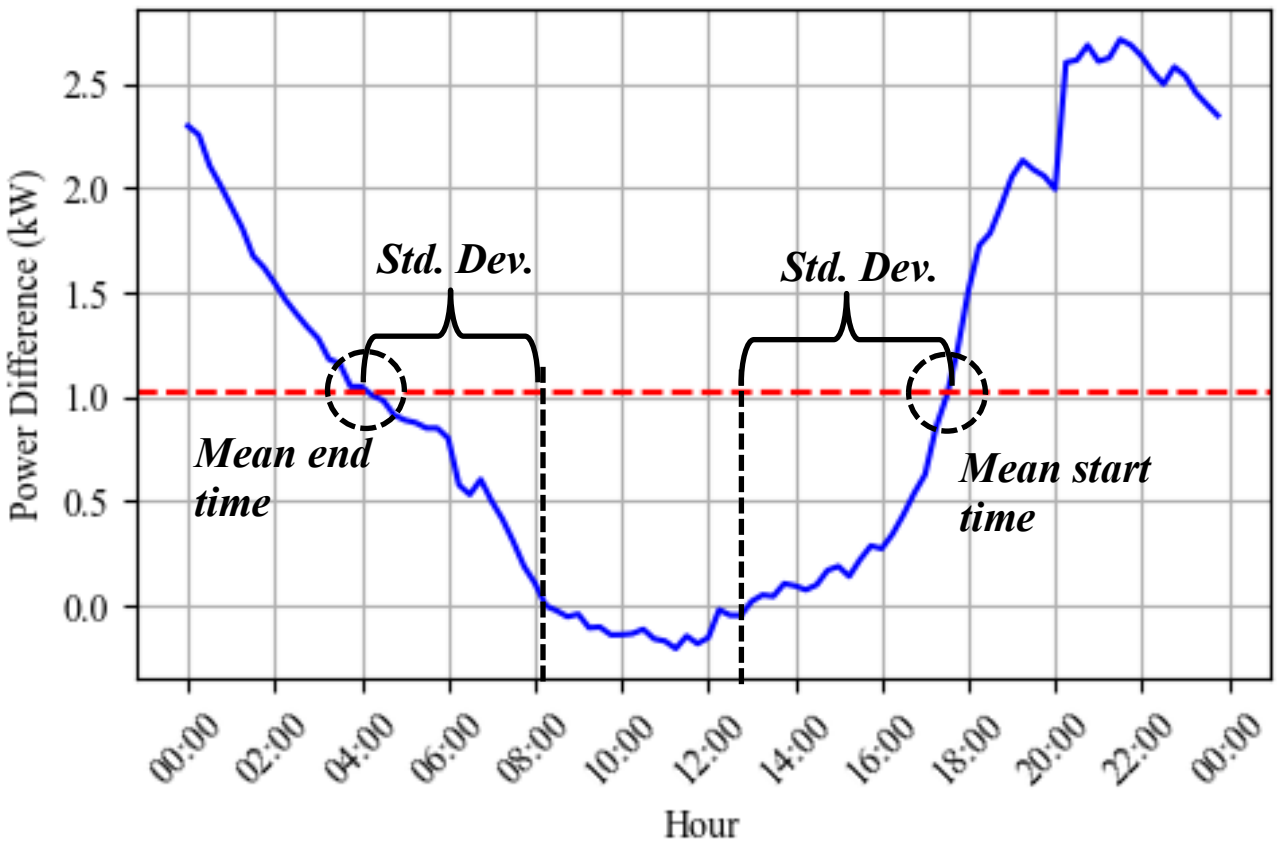

Fig. 4: Difference in load between EV meters and non-EV meters, with daily average difference marked in red.

Probabilities for starting charge time and ending charge time can be stated for each meter with a registered EV charger in the distribution feeder, based on the load difference in Fig. 4 and the average load shown by the red-dashed line. The mean $\mu$ can be taken to be the time at which the power difference is 1.024 kW, and the standard deviation $\sigma$ for starting charge times can be taken as the time between the point of zero difference and the occurrence of the mean in the afternoon. Similarly, for ending charge times, the time between the occurrence of the mean in the morning and the time of zero difference can be used as a standard deviation as well. These are all labeled in Fig. 4, and yield the statistical parameters for two normal distributions for probabilities of starting and ending charge times, summarized in TABLE II. These parameters create the probability density functions displayed in Fig. 5 that can be used to estimate initial and ending charge times of a single day for every single EV present in the distribution feeder. However, as it can be seen, a normal distribution in this case suffers from the drawback the distribution smooths out any potential non-stationary or extreme tail behaviors, corresponding to the end/beginning hours of the day. This is not representative of daily behaviors, and thus, a von Mises distribution could provide results that are more descriptive of periodic behaviors, as this distribution implements circular, statistics instead.

TABLE II: Statistical parameters for normal distributions used to estimate starting and ending EV charge times.

| Starting Charge Time | | Ending Charge Time | |
| --- | --- | --- | --- |
| **Mean ($\mu$)** | **Standard Deviation ($\sigma$)** | **Mean ($\mu$)** | **Standard Deviation ($\sigma$)** |
| 17:30 | 5.25 hrs | 4:15 | 4 hrs |

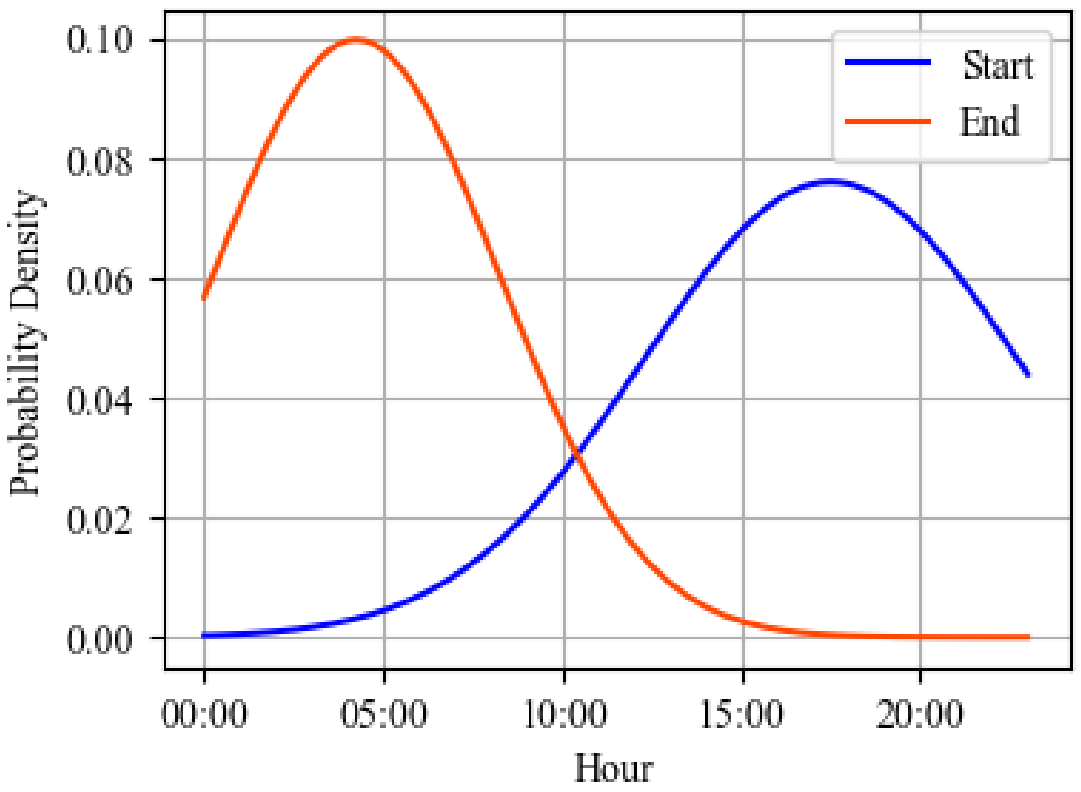

Fig. 5: Normal distributions for starting and ending EV charge times.

The von Mises distribution is more applicable for representing probability distributions based on periodic parameters, such the hours of the day. While the normal distribution utilizes the shape parameters mean ($\mu$) and standard deviation ($\sigma$), the von Mises distribution uses $\mu_v$ and $\kappa$, known as the mean direction and the concentration parameters, respectively, and are analogous to the linear mean and variance of the normal distribution, and can be related as follows [28]:

$$\mu_v = \mu \left(\frac{2\pi}{T}\right) \tag{2}$$

$$\kappa = \frac{1}{{\sigma_v}^2} \left(\frac{2\pi}{T}\right) \tag{3}$$

$$\sigma_v = \sigma \left(\frac{2\pi}{T}\right) \tag{4}$$

Implementing the von Mises distribution mapping the linear statistical parameters of TABLE II using equations (2)-(4), we obtain the probability density functions plotted in Fig. 6 which, compared to the normal distribution of Fig. 5, shows how the end-behaviors are no longer smoothed out, and instead follow a more periodic pattern, which continues the beginning and ending patterns of each distribution. However, while the von Mises distribution is a more accurate representation for cyclical daily patterns such as daily EV charging behavior, the differences between the results on overall load profile, conductor temperature, and in turn cable quantifiable lifetime ended up being negligible when using either distribution. Thus, for the scope of this paper, the use of either distribution would yield similar results. Nonetheless, for other applications with a focus centered more on the daily EV charging behavior, the von Mises distribution of Fig. 6 could provide more accurate results over the normal distribution of Fig. 5.

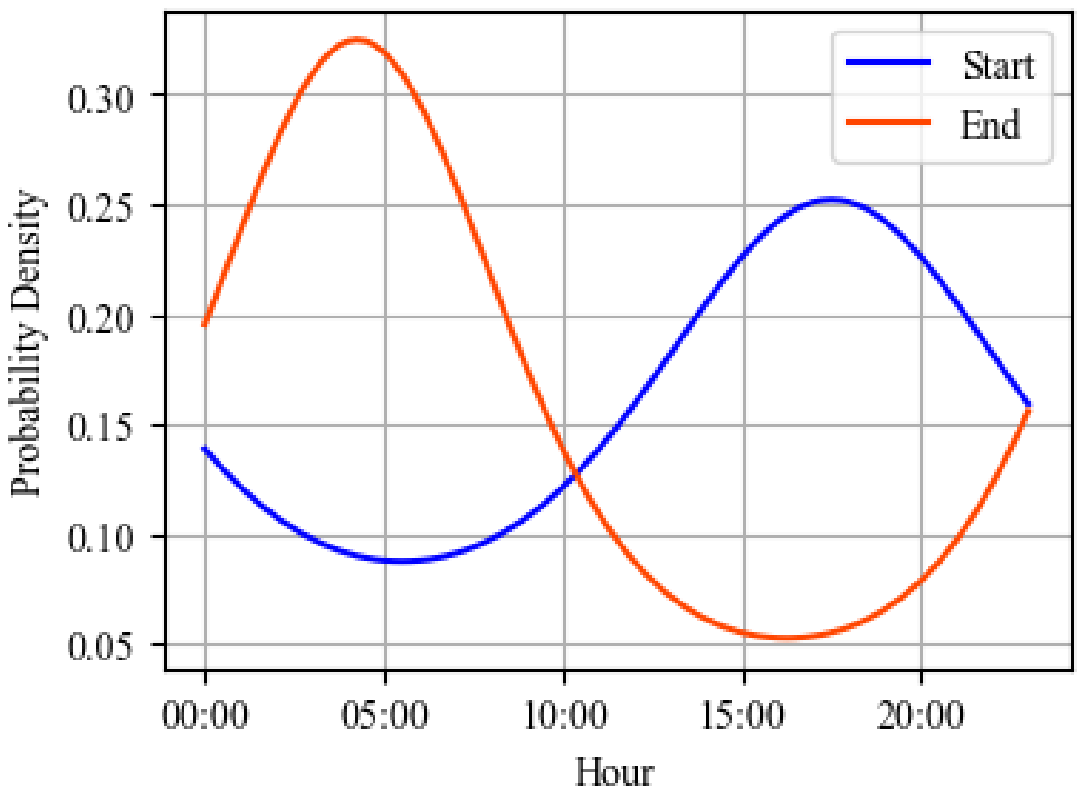

Fig. 6: Von Mises distributions for starting and ending EV charge times, considering periodicity of daily charging behavior.

### *2) EV Charging Power Estimation*

As shown in Fig. 3, the data on individual customer meters does not explicitly indicate how much the EV charging is consuming alone. Instead, an estimate of how much power a single EV charger consumes on average is obtained based on the difference between peak load between EV and non-EV meters. For this purpose, state estimation can be used to provide an estimate of how much power EV chargers use on average in this distribution feeder for different single-phase laterals coming out of the main feeder. For $N$ number of laterals, a system of $N$ linear equations of only two variables can be constructed. The equations will have the form of (5), where $a_n$ is the number of non-EV meters at a single lateral $n$, $b_n$ is the number of EV meters, $X$ is the average power associated with non-EV meters in kW, $Y$ is the average power associated with EV meters in kW, and $P_n^{peak}$ is the peak power recorded at a single lateral $n$ in kW.

$$a_n X + b_n Y = P_n^{peak} \tag{5}$$

Solving a system of two variables having more than two equations is infeasible if the equations are not linearly dependent. Therefore, a state estimation method can be carried out instead, using a least-squares approach. This method would provide an estimate of the two variables $X$ and $Y$ by implementing the unconstrained optimization represented in (6) [29]. The purpose of this optimization is solely to obtain average peak load of EV customers and non-EV customers, whose difference would provide an average power consumption of EV chargers in this case scenario.

$$min\, J(X,Y) = \sum_{n=1}^{N} \left(P_n^{peak} - a_n X - b_n Y\right)^2 \tag{6}$$

Moreover, the expression in (6) can be rewritten in matrix form as in (7), where $I$ is an $N*N$ identity matrix, $\theta = \begin{bmatrix} X \\ Y \end{bmatrix}$, and $H = [a \quad b]$.

$$J(\theta) = [P^{peak} - H\theta]^T I^{-1} [P^{peak} - H\theta] \tag{7}$$

To minimize $J$, its gradient must be obtained and set equal to zero to later solve for the estimated values of $X$ and $Y$. The gradient of $J$ is given by (8), and solving for $\theta$ gives the equation expressed in (9).

$$\nabla_\theta J(\theta) = -2H^T I^{-1} P^{peak} + 2H^T I^{-1} P^{peak} H \tag{8}$$

$$\theta = \begin{bmatrix} X \\ Y \end{bmatrix} = [H^T I^{-1} H]^{-1} H^T I^{-1} P^{peak} \tag{9}$$

Using the CNP data for peak power demand values of each single-phase lateral in the feeder, an estimate for $X$ and $Y$ is obtained of 6.43 kW and 16.33 kW, respectively. These are the estimated average demand for meters without and with registered EVs, respectively. Thus, the average power of an EV charger can be estimated from the difference between these two quantities, giving an estimate of around 9.9 kW average EV charging power, which is consistent with what a level-2 EV charger could consume [30].

Using this estimated EV charging power along with the normal distributions of Fig. 5, random starting and ending charge times for every single EV in the distribution feeder can be estimated, then the amount of load corresponding to EV charging can be identified from the overall load profile of the available load data for the entire feeder. Removing this charging load will leave behind only the base load, which is explained in the next subsection. Once base load is obtained and projected with traditional methods, EV charging load can be estimated for the future using this same method.

## *C. Base Load*

While the overall electricity demand is constantly increasing globally, distribution planning is performed in a way that substation circuits’ load does not surpass a certain limit, depending on their distribution voltage level. For example, the 34.5 kV distribution feeders considered in this paper are planned to maintain a base load typically under 30 MVA each, and circuit reconfiguration is planned and carried out to maintain all circuits of a substation under this level. Because of this planning as well as improvements in energy efficiency, the base load of a substation’s circuit may actually appear to decrease over time. This is the case for a particular 34.5 kV substation in CNP’s service area, whose average load appears to decrease at a rate of -532.8 kW per year from 2014 to 2023, as shown in Fig. 7. Thus, it is safe to assume that this trend should continue, at least for the base load. However, introducing EV charging will be shown to actually increase the overall load, even with this projected decrease in base load.

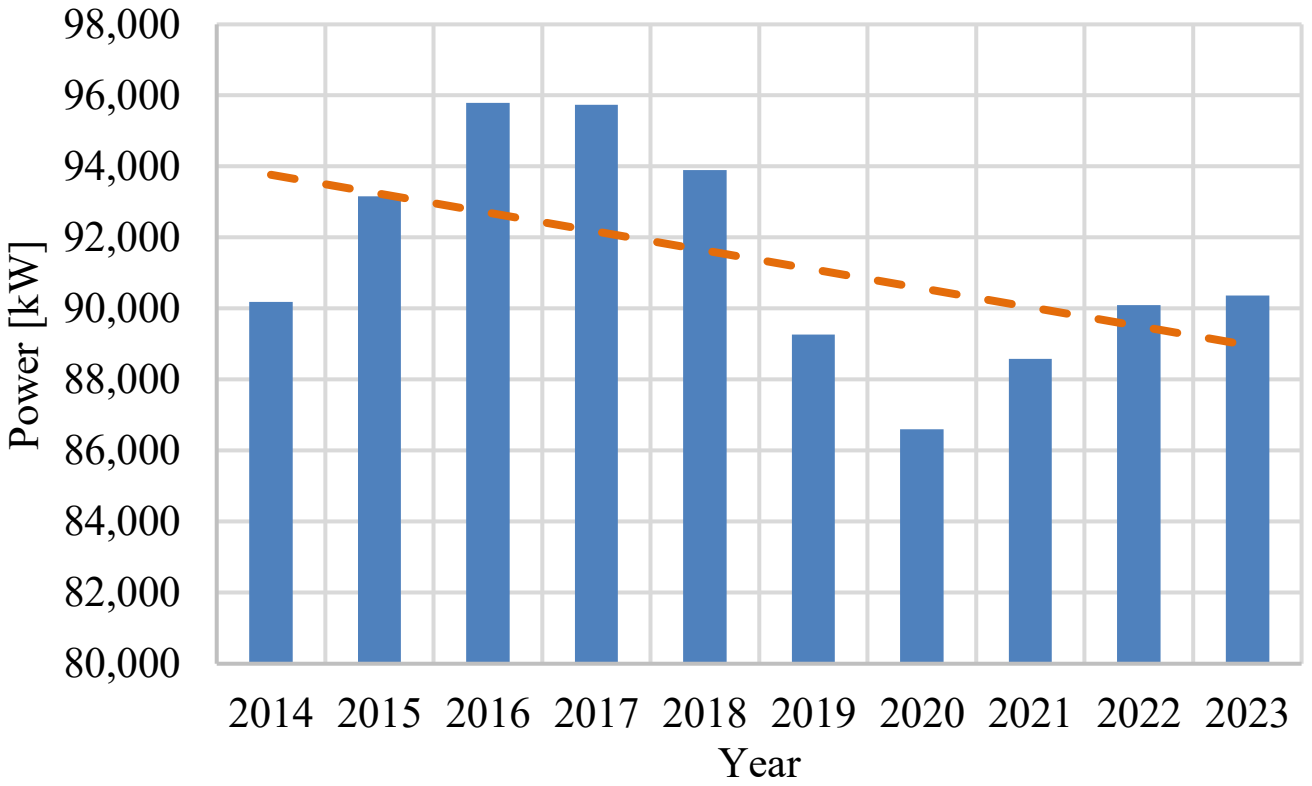

Fig. 7: Yearly average load in the case scenario's substation and linear decrease trend on average load.

## *D. Full Load Projection*

The overall base load decrease trend of the substation can be used to estimate future load profiles for individual feeders of the substation, assuming they follow this very same trend. This is done by taking the load shape of five consecutive years and scaling it by the corresponding average load for every year, as determined by a linear regression of the historical load, such as in Fig. 7 for the substation load. In this way, base load approximations can be obtained, and EV charging load can be estimated using the EV adoption numbers projections following an S-curve, along with random estimation for starting and ending charge times for every single EV in the feeder, with the normal distribution probabilities of Fig. 5, assigning an average EV charging power of 9.9 kW.

## III. CABLE THERMAL DEGRADATION

Power cables degrade over time due to multiple factors such as mechanical damage, electrical loading, cable heating, and various environmental conditions. For distribution-level power cables, especially underground cables, mechanical and electrical damage can be considered insufficient to cause a significant degradation in cable lifespan. Thus, cable aging in these cases can be attributed mostly to thermal operating conditions [31]. In this paper, we consider the Arrhenius-Weibull thermal degradation model to estimate cable aging as a function of the cable's conductor temperature.

### *A. Arrhenius-Weibull Distribution for Cable Aging*

The Weibull probability distribution is given by (10), where $\beta$ is a shape parameter and $L$ is a scale parameter that can be represented by the component's lifespan [10], [23].

$$F_T(t) = 1 - e^{-\left(\frac{t}{L}\right)^{\beta}} \tag{10}$$

To determine the shape parameter $\beta$, data points are needed that represent failure probabilities $F_T$ at certain times $t$ corresponding to the elapsed time since the cable was newly deployed to the time of failure. These probabilities could be obtained from a normal distribution constructed from data using the following relation [10]:

$$\ln\left\{\ln\left(\frac{1}{1-F_T}\right)\right\} = \beta[\ln(t) - \ln(L)] \tag{11}$$

If the left-hand side of (11) is plotted versus $\ln(t)$ and a linear regression is performed, we can obtain $\beta$ from the slope, and $\ln(L)$ would simply be a horizontal shift of the line.

Now, the scale parameter $L$ can be substituted with the Arrhenius model [10], [23], represented by (12) where $L(\theta_c)$ represents the lifespan in units of years of the cable after being exposed to a constant temperature $\theta_c$ in units of Kelvin. Combining (12) with (10) yields the Arrhenius-Weibull cumulative failure probability form, given by (13).

$$L(\theta_c) = A \cdot e^{\left(\frac{B}{\theta_c}\right)} \tag{12}$$

$$F_T(t) = 1 - e^{-\left(\frac{t}{A \cdot e^{\left(\frac{B}{\theta_c}\right)}}\right)^{\beta}} \tag{13}$$

This Arrhenius-Weibull model, with certain shape parameter values for $A$ and $B$, is supposed to correctly map the cable lifespans to constant temperature exposures. With data for lifespans after exposing cables to certain temperatures, the following representation of said data can be made as shown in (14). Plotting $\ln(L)$ versus $1/\theta_c$ and performing a linear regression yields a line whose slope would be $B$ and whose vertical intercept would correspond to $\ln(A)$. Therefore, for the Arrhenius-Weibull model, the data needed are 1) cable failure ages: time elapsed after installation when the cable failed and required replacement for multiple instances; and 2) average temperature each cable that failed was exposed to.

$$\ln(L) = B\frac{1}{\theta_c} + \ln(A) \tag{14}$$

Temperature data as well as failure events under different temperatures and/or electrical loading averages are largely absent in literature for TRXLP. However, one particular empirical study performed for XLPE distribution cables determined shape parameter values that would result in a nominal lifespan of 40 years, assuming a constant temperature of 90 °C. The values were determined to be $A$ = 2.4114 years, $B$ = 1020 K, and $\beta$ = 1.4 [23]. Because of the material similarities (since TRXLP is manufactured based on XLPE [14]), the use of these parameters is assumed to be acceptable for the scope of this study, especially since they are mainly used for statistical thermal stress degradation estimations, which affect the chemical structure of cross-linked polyethylene.

These shape parameters yield the quantifiable life estimation formula based on the Arrhenius model shown in (15), creating the relation plotted in Fig. 8, where it can be noted that if the temperature is kept at 90 °C, the estimated lifetime will indeed be 40 years. Anything higher will yield less than 40 years and any temperature lower than 90 °C will yield more than 40 years of cable lifetime.

$$L(\theta_c) = 2.4114 \cdot e^{\left(\frac{1020}{\theta_c}\right)} \tag{15}$$

Once $L$ is calculated, it can then be used in the Weibull distribution to calculate failure probability at that estimated conductor lifetime, as shown in (16). Thus, at 90 °C, the failure probability after 40 years will be 63.21%, and after 50 years it will be 74.51%, and so on.

$$F_T(t) = 1 - e^{-\left(\frac{t}{L(\theta_c)}\right)^{1.4}} \tag{16}$$

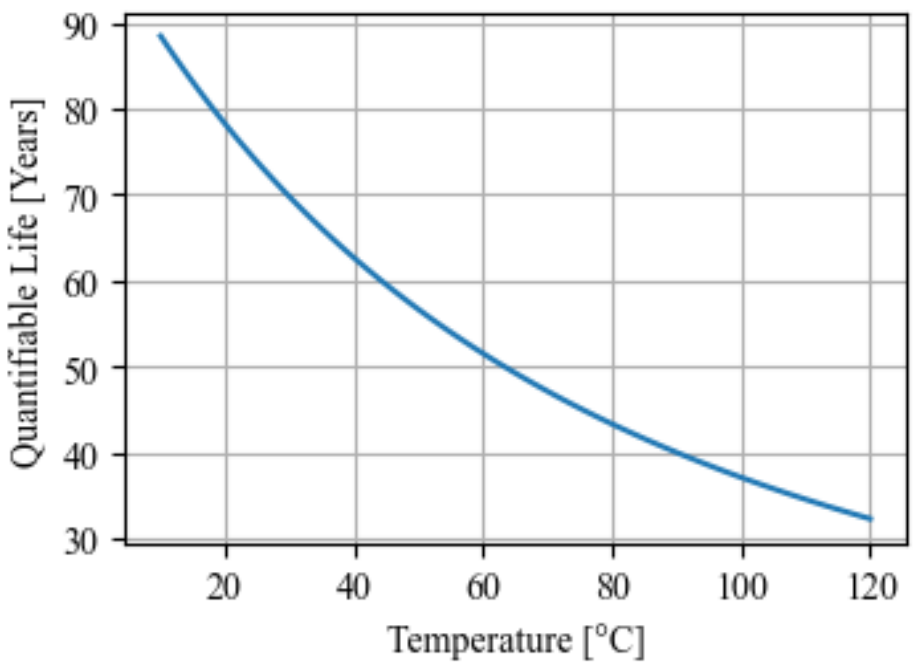

Fig. 8: Estimated distribution cable quantifiable life as a function of constant conductor temperature.

It is important to recognize that the conductor, of course, will not always be held at the same constant temperature in a practical scenario. Instead, the conductor temperature will vary as a function of electrical current loading, as well as the temperature of the immediate surroundings. Depending on the time interval resolution at which temperature and load data are given, the remaining lifetime can be estimated by obtaining an average of the quantifiable life at the conductor temperature registered at every time interval. This can be done with the expression given in (17).

$$L_T = \frac{1}{T}\sum_{p=1}^{T} A e^{\left(\frac{B}{\theta_{c,p}}\right)} \tag{17}$$

So, as an example, if for the next 4 years after installation the conductor temperatures were 100 °C, 85 °C, 55 °C, and 110 °C, the conductor lifetime will be estimated at 41.81 years, and at the end of the 4 years, the failure probability of this conductor due to thermal degradation will be 3.67% based on the Weibull distribution. This estimation can also be done with hourly temperature data. However, in such a case, $T$ will need to be the total number of hours in the dataset rather than the total number of years.

It is important to note that (17) constitutes an arithmetic average of temperature-dependent quantifiable life, while real material degradation, involving other physical and chemical changes aside from thermal stress, most likely would result in a nonlinear relation between quantifiable life and temperature. Therefore, further research on the nonlinear behavior of TRXLP thermal degradation would be required for a more accurate quantifiable lifespan estimation. At the time of the study, and with the experimental information of cross-linked polyethylene insulators, a linear relation was decided to simplify the task of calculating cable lifetime and failure probabilities for such a large dataset and multi-year estimations in 15-min intervals.

## B. Single-Phase Conductor Temperature Models

The case studies in this paper correspond to the thermal analysis of the main three-phase feeders that directly come out of the substation, as well as the single-phase lateral cables that branch out of the main feeder and go to distribution level transformers. The single-phase laterals in this CNP case scenario utilize 1/0 M CPRESS AL 35 kV 345 mils 100% TRXLP cables. While this cable is not necessarily the same as an XLPE, the material composition is similar [14]. Because of this and the lack of empirical investigation into the thermal degradation of TRXLP, the shape parameters stipulated for XLPE in the previous subsection are still used as good approximations.

The geometrical composition of CNP’s cables indicates that these are composed of 6 material layers. These correspond to the conductor at the center, followed by a conductor shield, an insulation layer, an insulation shield, a concentric neutral, an overall Linear Low-Density Polyethylene (LLDPE) jacket, and, since these are underground cables, an additional $7^{th}$ layer corresponding to the PVC conduit is included in the cable modeling. The cross-sectional area of such a cable is illustrated in Fig. 9. For this cross-section, the radii of each layer, as well as relevant material properties, are given in TABLE III.

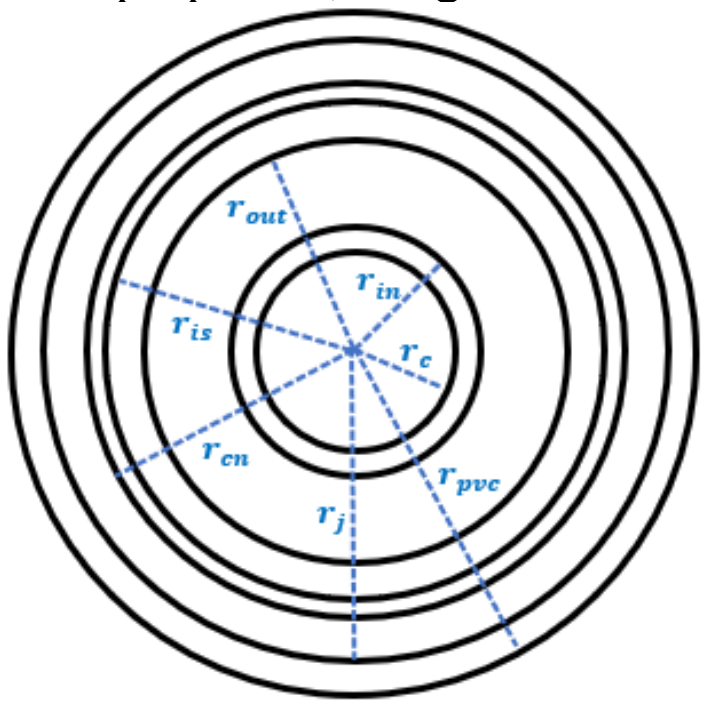

Fig. 9: Cross-sectional area of CNP underground single-phase TRXLP lateral cables.

A thermal model for a single cable can be simply derived from heat transfer theory for the case of a cylinder with outwardly radial heat conduction. The conductor’s only heat transfer path will be through all the layers between the conductor and the underground surroundings. This thermal model is defined by (18), where $Q_c$ represents the Joule losses, $q_{c,g}$ denotes the heat conduction from the conductor to the surroundings, $q_c{}^i$ denotes the internally absorbed heat by the conductor, all in units of Watts. $I_L$ denotes the load current in Amps, $R_{AC}$ denotes the conductor’s AC resistance in Ohms, $\theta_c$ and $\theta_g$ denote the conductor and underground surrounding temperatures in units of Kelvin, respectively, $m_c$ and $C_{P,c}$ denote the conductor’s mass in kilograms and specific heat capacity in J/kg•K, respectively, and $R_{th}$ denotes the overall thermal resistance of all the layers between the conductor and the surroundings in units of K/W [32]. This model can be used to create a relation for conductor temperature as a direct bivariate function of underground surrounding temperature and electrical load current.

$$Q_c = q_{c,g} + q_c^i \tag{18a}$$

$$Q_c = {I_L}^2 R_{AC} \tag{18b}$$

$$q_c^i = m_c C_{P,c} \frac{\Delta\theta_c}{\Delta t} \tag{18c}$$

$$q_{c,g} = \frac{\theta_c - \theta_g}{R_{th}} \tag{18d}$$

$$\begin{aligned} R_{th} = \frac{1}{2\pi l} \Bigg[ & \frac{ln\left(r_{in}/r_c\right)}{k_{cs}} + \frac{ln\left(r_{out}/r_{in}\right)}{k_{in}} + \frac{ln\left(r_{is}/r_{out}\right)}{k_{is}} + \\ & \frac{ln\left(r_{cn}/r_{is}\right)}{k_{cn}} + \frac{ln\left(r_j/r_{cn}\right)}{k_j} + \frac{ln\left(r_{pvc}/r_j\right)}{k_{pvc}} \Bigg] \end{aligned} \tag{18e}$$

TABLE III: Thermal conductivities and dimensions of each layer of the single-phase TRXLP lateral cable [33]-[36].

| Layer | Radius [in] | Thermal Conductivity [W/m·k] |
| --- | --- | --- |
| Conductor | 0.176 | - |
| Conductor Shield | 0.231 | 0.23 |
| Insulation | 0.536 | 0.32 |
| Insulation Shield | 0.591 | 0.23 |
| Concentric Neutral | 0.655 | 387 |
| Overall Jacket | 0.705 | 0.27 |
| PVC Conduit | 0.818 | 0.14 |

This algebraic thermal model for the single-phase lateral was also validated by using Autodesk Fusion, which is a cloud-based platform integrating tools such as CAD, CAM, CAE, and CB design, to allow the user to create 2D and 3D designs, and perform physics simulations such as thermal modeling, utilizing the finite element method (FEM) behind the scenes [37]. Material properties can be assigned to different sections of the design to model such properties as thermal conductivity, specific heat, etc. Fig. 10 shows the 2D modeling for the single-phase lateral cable illustrated in Fig. 9, depicting the different cable layers made of different materials, as well as the FEM triangular mesh used to approximate the thermal gradient of the thermal conductivity.

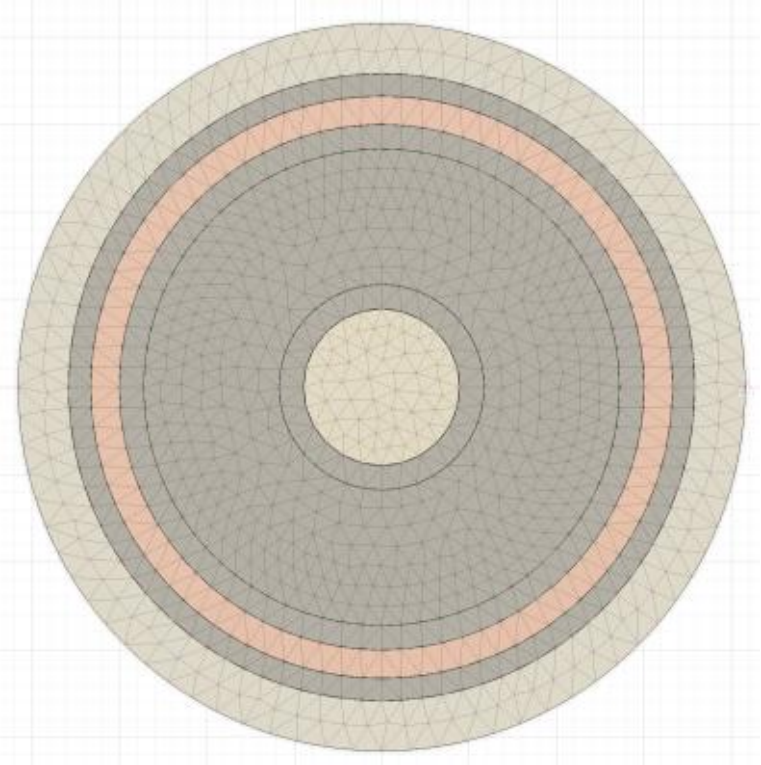

Fig. 10: Single-phase lateral 2D cross-sectional FEM model created in Autodesk Fusion.

Thermal simulation results from Autodesk Fusion compared to the results obtained with the algebraic thermal model detailed in (18) validate the accuracy of our proposed model, and conversely; as a result, Autodesk Fusion is also adopted for modeling the three-phase duct bank feeder model in the next subsection. The results of this single-phase thermal model from the algebraic model (18) and from the Autodesk Fusion model are summarized in TABLE IV, which, in the Kelvin scale for absolute temperature, results in an average percent error from the algebraic model to the Fusion model of roughly 1.13%.

TABLE IV: Single-phase model evaluation between algebraic and Autodesk Fusion models, based on load current and ground temperature inputs.

| Load Current [A] | Ground Temperature [°C] | Conductor Temperature [°C] | |
| --- | --- | --- | --- |
| | | **Algebraic Model (18)** | **Autodesk Fusion Model** |
| 400 | 30 | 61.35 | 67.26 |
| 300 | 20 | 39.09 | 37.48 |

## *C. Three-Phase Thermal Model*

In our case scenario, the line-to-line voltage level of these distribution cables is 34.5 kV, and a thermal model is constructed to represent the duct bank which encloses the F1 feeder, surrounded by eight other neighboring feeders, as in the real-life scenario provided by CNP.

Obtaining an algebraic model for this three-phase main feeder case scenario is virtually impossible, as the geometry of this case is quite complex. The main feeders coming out of a substation are configured in bundled concrete duct banks located underground. The phases of each feeder consist of 35kV 1250 kcmil CPRESS AL 100% EPR 105C 15CN PVC jacket cables that are placed inside PVC conduits in trefoil formation, and multiple conduits are encased inside these duct banks.

This particular configuration creates complicated 2D thermodynamics as the heat of one feeder is expected to impact the other, and the heat originates from each cable of the three-phase bundle of each feeder. A geometric representation of one of the underground sections of our case scenario with many neighboring feeders is shown in Fig. 11. Out of this underground section, two feeders that reported the highest loads are used as for the case scenario used in the thermal degradation analysis. These feeders will be called F1 and F2, which correspond to the middle top and middle bottom feeders depicted in Fig. 11, respectively. The projected base load as well as full load, including estimated EV charging for each of these feeders, are detailed in Section IV.

### *1) Finite Element Method (FEM) Modeling*

A scenario this complex requires finite element methods (FEM) to compute the actual temperature distribution across the underground duct bank cross-section. To construct an FEM model, Autodesk Fusion is once again used, assigning appropriate material properties to each layer and material component of this underground duct bank section. The physical model of the 2D duct bank cross-section created in Autodesk Fusion is shown in Fig. 11.

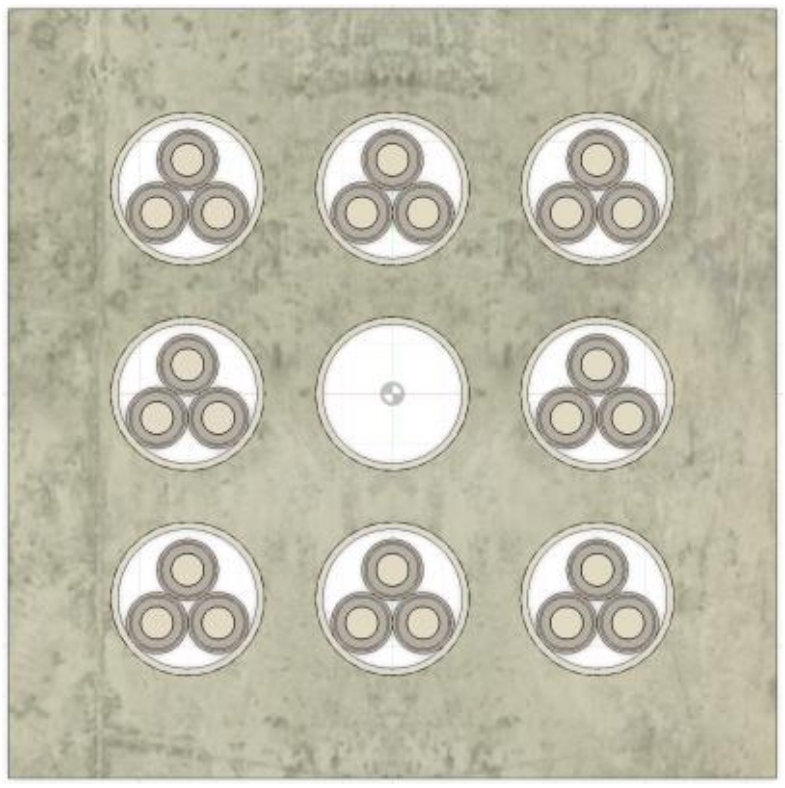

Fig. 11: Underground section of main feeder duct bank with multiple feeders inside a PVC conduit in trefoil formation.

To determine cable degradation, the conductor temperature of each phase from each feeder must be determined for every single time interval of the entire cable lifespan. Fig. 12 demonstrates the model’s ability to compute conductor temperatures by generating the gradient across the duct bank cross-section. This specific simulation was performed by applying a current of 418.37 A to both the center-top feeder (F1) and the surrounding feeders (F2), with a fixed boundary temperature of 20 °C, representing the surrounding underground temperature. Fig. 12 also illustrates the triangular mesh applied to achieve these results.

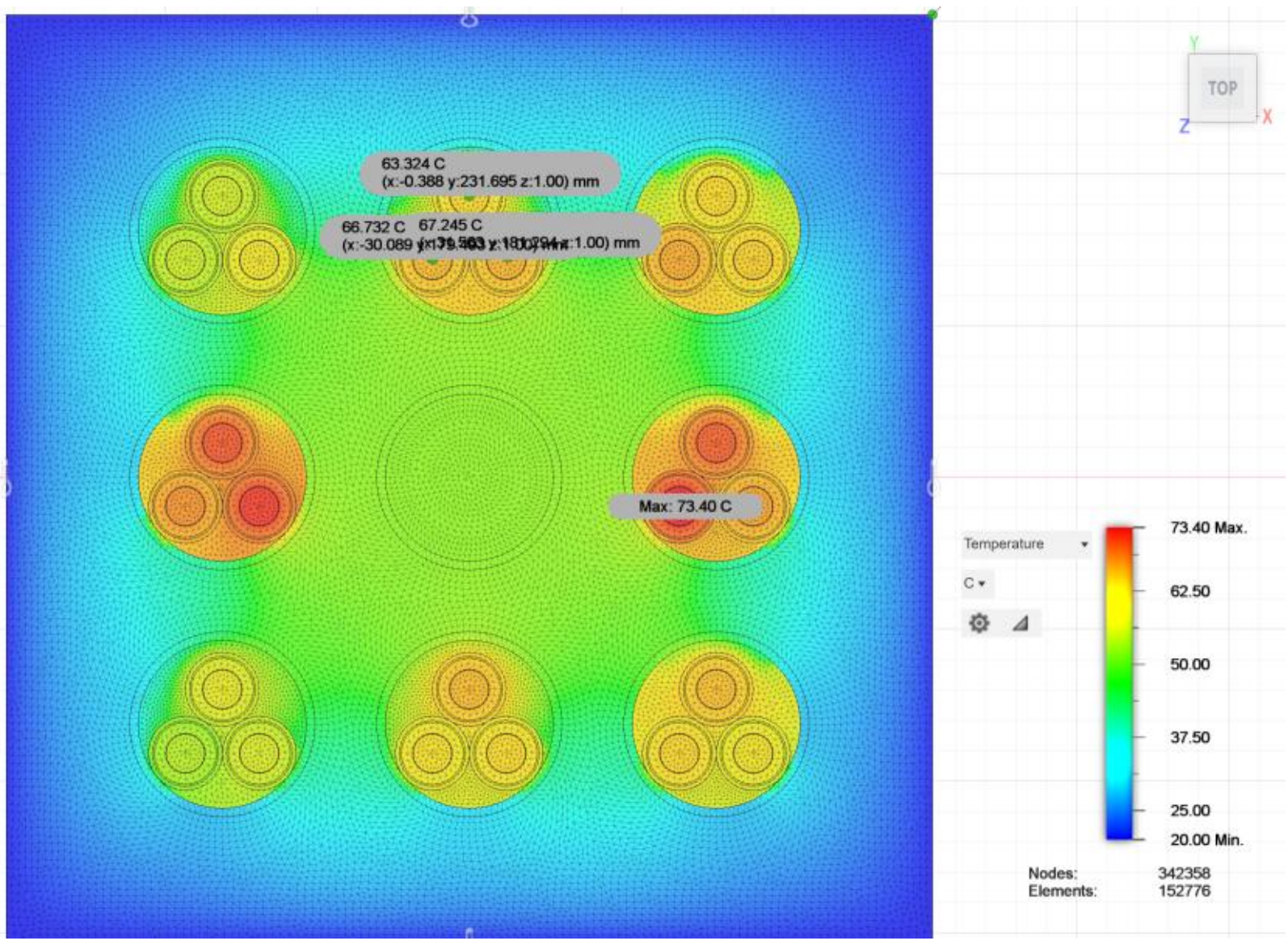

Fig. 12: Temperature gradient results from Autodesk Fusion when using inputs for underground temperature of 20 °C, and F1 and F2 currents of 418.37 A.

### 2) *Machine Learning-Assisted Temperature Estimation*

The ML model used in this case is a Fully Connected Neural Network (FCNN) with input features for line current of F1 and F2, and underground surrounding temperature, and the output labels are the temperature of each phase of F1. Optimal FCNN model parameters were determined using Optuna [38], and they are summarized in TABLE V. Moreover, the purpose of this ML model is only to be able to determine future conductor temperature without having to manually simulate every time interval instance of data with the FEM model in Autodesk Fusion, which would have been practically impossible for our scenario when considering that each simulation was taking around 4 minutes, and the conductor temperature had to be projected up to 2080 in 15-minute intervals. Instead, inferences from the FCNN model take fractions of a second, and can be automated to handle inferences for all our datapoints, providing huge computational efficiency benefits.

TABLE V: Optimal FCNN machine learning model parameters.

| **ML Model** | | FCNN |
|---|---|---|
| **Num. of Neurons** | **Layer 1** | 32 |
| | **Layer 2** | 16 |
| | **Layer 3** | 16 |
| | **Layer 4** | 512 |
| | **Layer 5** | 32 |
| **Activation Function** | | ELU |
| **Learning Rate** | | 0.0001 |
| **Batch Size** | | 2 |
| **Num. of Epochs** | | 250 |

The FCNN is trained using the 9-duct bank case scenario depicted in Fig. 11. 120 different input combinations were randomly selected from the real data on F1 and F2 load, and underground temperature, and 96 of the 120 test cases are used for training, 12 for validation, and 12 for testing. The training and validation loss over 250 epochs are displayed in Fig. 13.

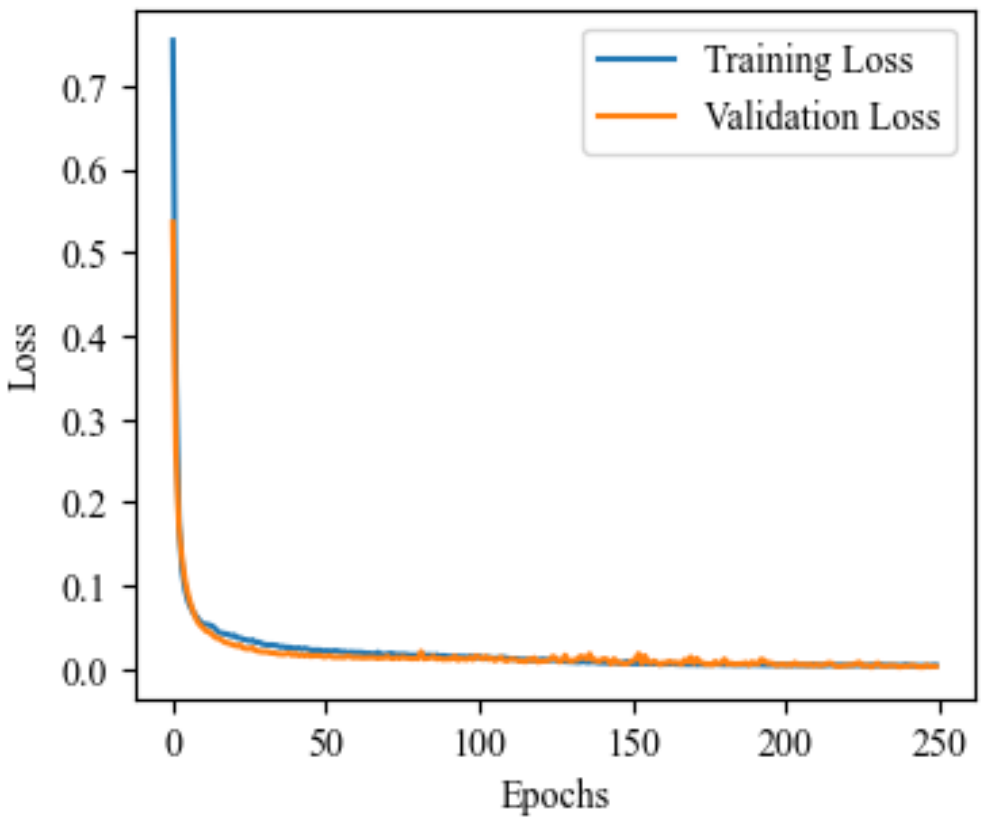

Fig. 13: Training and validation loss performance of FCNN model for three-phase conductor temperature estimation.

The average percent error of testing cases is 0.985%, with an nRMSE of 0.00812. The testing results are summarized in TABLE VI, which shows the temperature of each phase in F1, as estimated by the Autodesk Fusion FEM model, and by the FCNN model.

With an error this small, the proposed FCNN model is proven to be very accurate at modeling the 2D scenario of Fig. 11, making it appropriate for estimating conductor temperature for each phase of F1 that can be used in conjunction with the Arrhenius-Weibull model to estimate quantifiable lifetime and failure probabilities at different cable ages based on load and underground temperature data.

TABLE VI: Model testing results when evaluating the FCNN model against the Autodesk Fusion FEM-based model.

| **INPUTS** | | | **OUTPUT (From Fusion)** | | | **OUTPUT (From FCN model)** | | |
|---|---|---|---|---|---|---|---|---|
| **Underground Temp. [°C]** | **F1 Load Current [A]** | **F2 Load Current [A]** | **F1 Phase A Temp. [°C]** | **F1 Phase B Temp. [°C]** | **F1 Phase C Temp. [°C]** | **F1 Phase A Temp. [°C]** | **F1 Phase B Temp. [°C]** | **F1 Phase C Temp. [°C]** |
| **26.491** | **447.458** | **300.532** | 67.709 | 69.497 | 70.099 | 67.393 | 69.356 | 69.915 |
| **26.474** | **359.280** | **242.978** | 53.108 | 54.276 | 54.664 | 53.418 | 54.542 | 55.108 |
| **33.496** | **392.609** | **405.163** | 72.409 | 75.603 | 76.053 | 72.449 | 75.774 | 76.215 |
| **26.481** | **284.820** | **228.1183** | 44.355 | 45.377 | 45.620 | 44.959 | 45.933 | 46.334 |
| **33.013** | **296.072** | **240.691** | 52.454 | 53.59 | 53.853 | 53.213 | 54.529 | 54.659 |
| **32.221** | **451.663** | **392.207** | 78.902 | 81.912 | 82.515 | 78.611 | 81.702 | 82.270 |
| **24.442** | **303.886** | **211.999** | 43.695 | 44.584 | 44.860 | 44.509 | 45.417 | 45.759 |
| **26.491** | **282.335** | **206.153** | 43.396 | 44.234 | 44.473 | 44.138 | 44.971 | 45.358 |
| **25.041** | **485.363** | **349.319** | 74.723 | 77.133 | 77.835 | 74.217 | 76.958 | 77.493 |
| **20.328** | **184.422** | **129.607** | 27.437 | 27.769 | 28.870 | 27.754 | 28.056 | 28.249 |
| **26.478** | **722.845** | **320.133** | 123.915 | 126.020 | 127.592 | 121.677 | 124.373 | 125.036 |
| **31.372** | **356.556** | **302.139** | 60.123 | 61.911 | 62.292 | 60.217 | 62.326 | 62.558 |

# IV. CASE STUDIES

## A. *Underground Temperature*

To be able to estimate conductor temperature using the thermal models detailed in Section III, surrounding underground temperature is needed. While there is an evident relation between ambient air temperature and ground temperature, they are not necessarily the same, and their immediate correlation is heavily dependent on the underground depth. In the study presented in [18], it is proven that ground temperatures follow closely the air temperature fluctuations only in shallow depths, while at higher depths the ground temperature seems to follow only seasonal fluctuations of ambient temperature, with more steady temperature levels throughout the day.

Moreover, it is also noted in [18] that underground temperature tends to vary throughout the year by season as well, creating two different potential relations of underground temperature versus ambient temperature for spring-summer and fall-winter seasons. The depths considered in the case scenarios of this paper are roughly between 1.0 and 1.5 m deep. Therefore, the expressions of [18] for 1.0 m and 1.5 m depths are averaged, yielding the quadratic expressions of (19) and (20), which are used for the spring-summer and fall-winter seasons, respectively, which are used to determine underground temperature $\theta_g$ as a function of ambient temperature $\theta_a$ (all defined in °C), utilizing historical ambient temperature data from [24] for the Houston area.

$$\theta_g = 0.02145{\theta_a}^2 + 0.0318\theta_a + 9.02135 \tag{19}$$

$$\theta_g = -0.0238{\theta_a}^2 + 1.4944\theta_a + 3.0965 \tag{20}$$

The underground temperature does not seem to vary substantially in the year. The minimum temperature is around 10 °C and the maximum temperature is around 25 °C, while for ambient temperature, the minimum is around 5 °C and the maximum is around 27 °C [18]. This, combined with the fact that underground temperature at this depth does not seem to show fluctuating temperature levels on a daily basis [18], allows for determining the average monthly underground temperature from these quadratic regressions for the corresponding season from the average monthly ambient temperature. This temperature can be assigned to the 15th day of each month at 12:00 PM, and any temperature in between can be calculated using a linear interpolation, which is how a projected underground temperature profile is created to be used with the thermal models. The resulting underground temperature profile from this method compared to the historical ambient temperature is shown on Fig. 14.

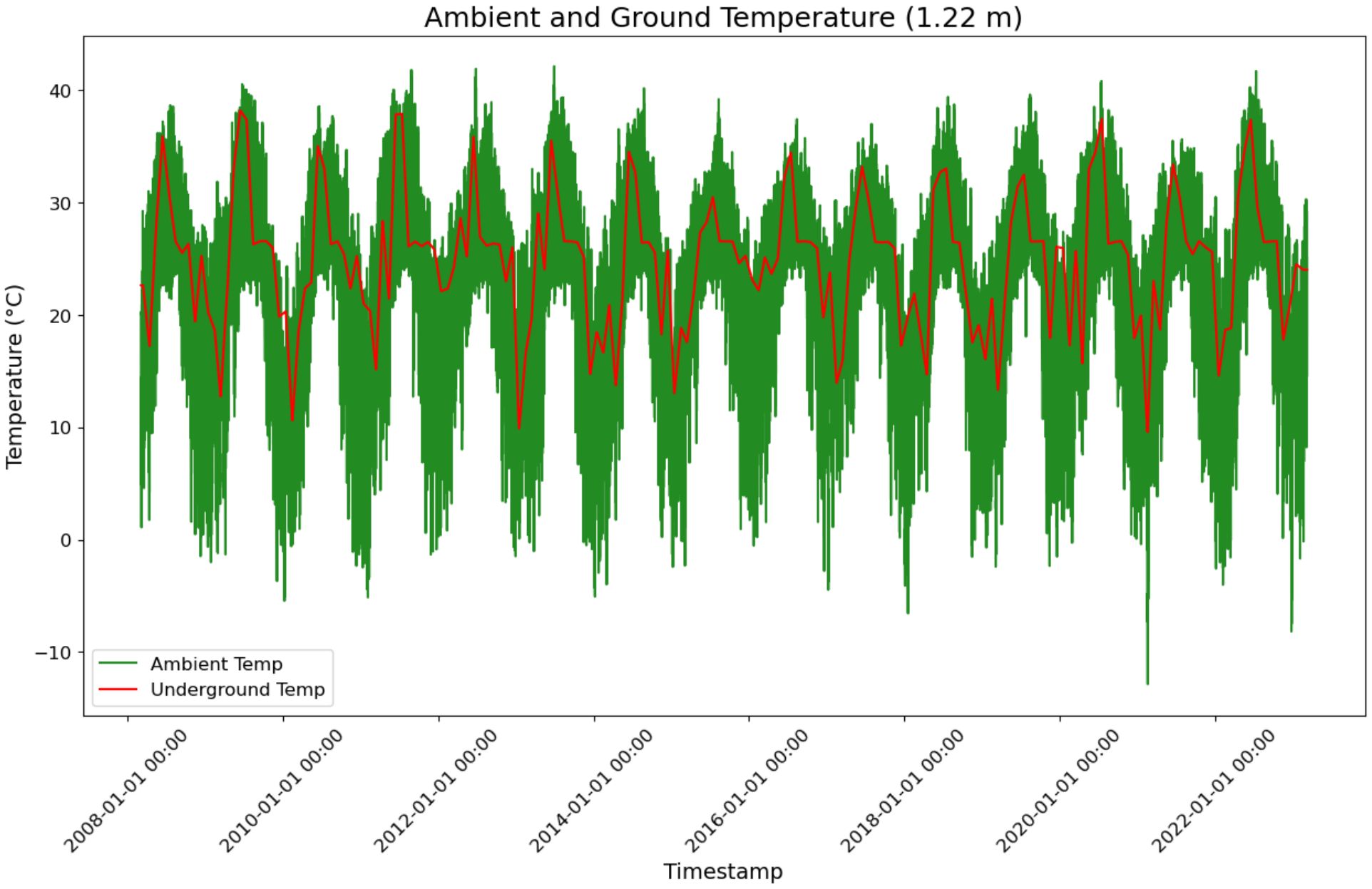

Fig. 14: Ambient temperature and estimated underground temperature at 1.22 m depth for the Houston area.

## *B. Loads on Single-Phase Lateral Cables*

The lateral cable with the highest load out of a total of 100 laterals coming out of the F1 feeder presented a peak load of 738.9 kW. This lateral has 101 total meters, with two of them having EVs registered by 2023. Using the theory from Section II, the S-curve projection assuming a worst-case scenario of eventual full adoption (i.e., $K = 101$) is presented in Fig. 15.

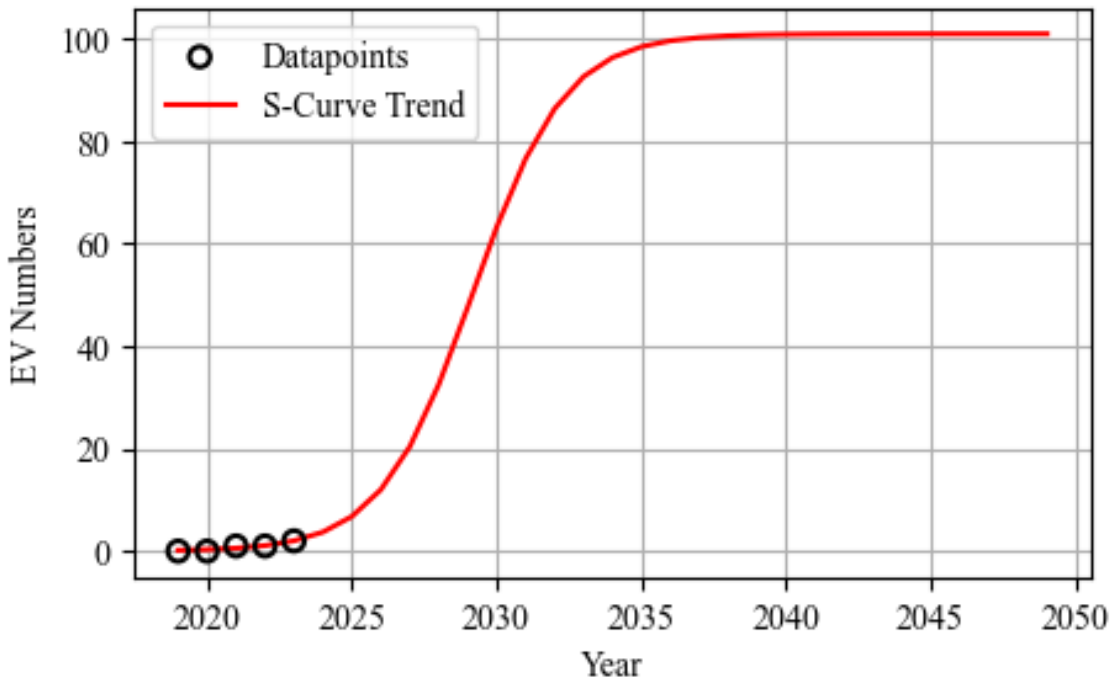

Fig. 15: S-curve EV numbers projections for the most-loaded lateral of F1.

Using this projection of EV numbers along with a base load projection using the same method previously used to determine substation base load, a full projected load profile can be obtained for this single-phase lateral. This load projection, along with the underground temperature projection, is used to compute a conductor temperature profile that can be used in the Arrhenius-Weibull model to determine quantifiable life and failure probabilities.

## *C. Loads on Three-Phase Main Feeder Cables*

The three-phase feeders being considered in this case scenario are the substation’s most heavily loaded feeders. F1 had a peak load of 32,141.1 kW and F2 had a peak load of 30,730 kW in 2023, respectively. Each of these feeders also recorded a total number of EVs of 122 and 30 in 2023, and both are considered to have a maximum market saturation of $K =$ 3,950 EVs. The corresponding S-curves projecting their future number of EVs are shown in Fig. 16. Using these EV numbers projections, both base load and full load including EV charging can also be obtained. In this case, the substation’s base load decreasing trend is used for both F1 and F2. The yearly average and maximum load for these projections are displayed in Fig. 17 and Fig. 18, respectively, showing the resulting load when using EV charging time estimations probability distributions of Section II.

Based on these load projections, it can be seen that the average load for both of these feeders remains under the 30 MW limit for a single feeder. However, the full load profile projections estimate that the load will be over 30 MW for a cumulative time of 5,244 days up to the year 2080 if no circuit reconfigurations are carried out to account for the load increase solely due to the increase in EV charging.

The cable degradation will be determined for F1. The load of F2 is used to elaborate a worst-case scenario in which all other neighboring feeders in the duct bank are assumed to have the same load as F2. This simplifies the test case and allows for a more efficient computation of the thermal model results.

Thus, the conductor temperature for every time interval, resulting from the thermal model relating underground temperature and feeder load, is computed for each phase, and the hottest temperature of the three is used in the Arrhenius-Weibull model.

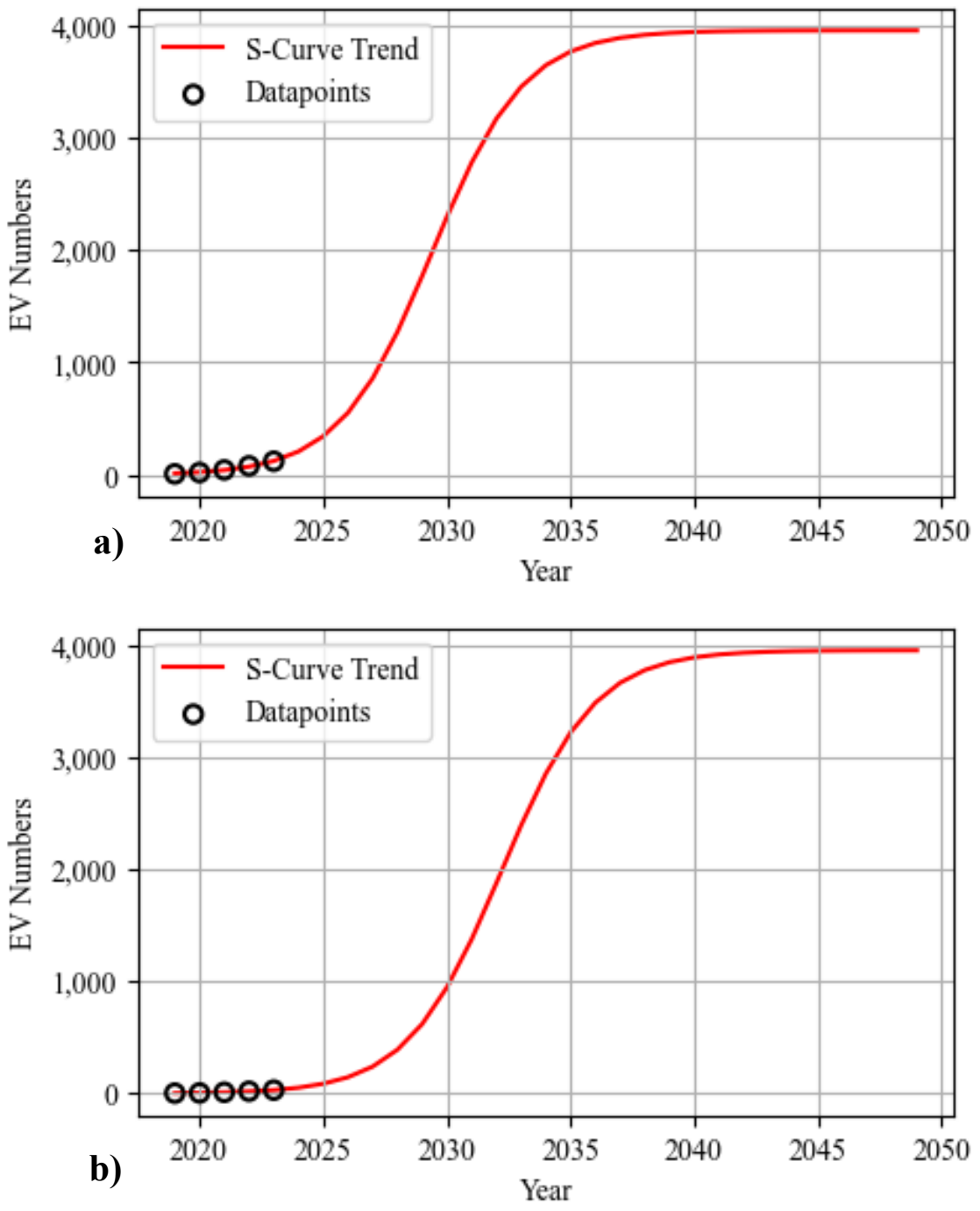

Fig. 16: S-curve projections of EV numbers for a) F1 and b) F2 feeders of the case scenario's substation.

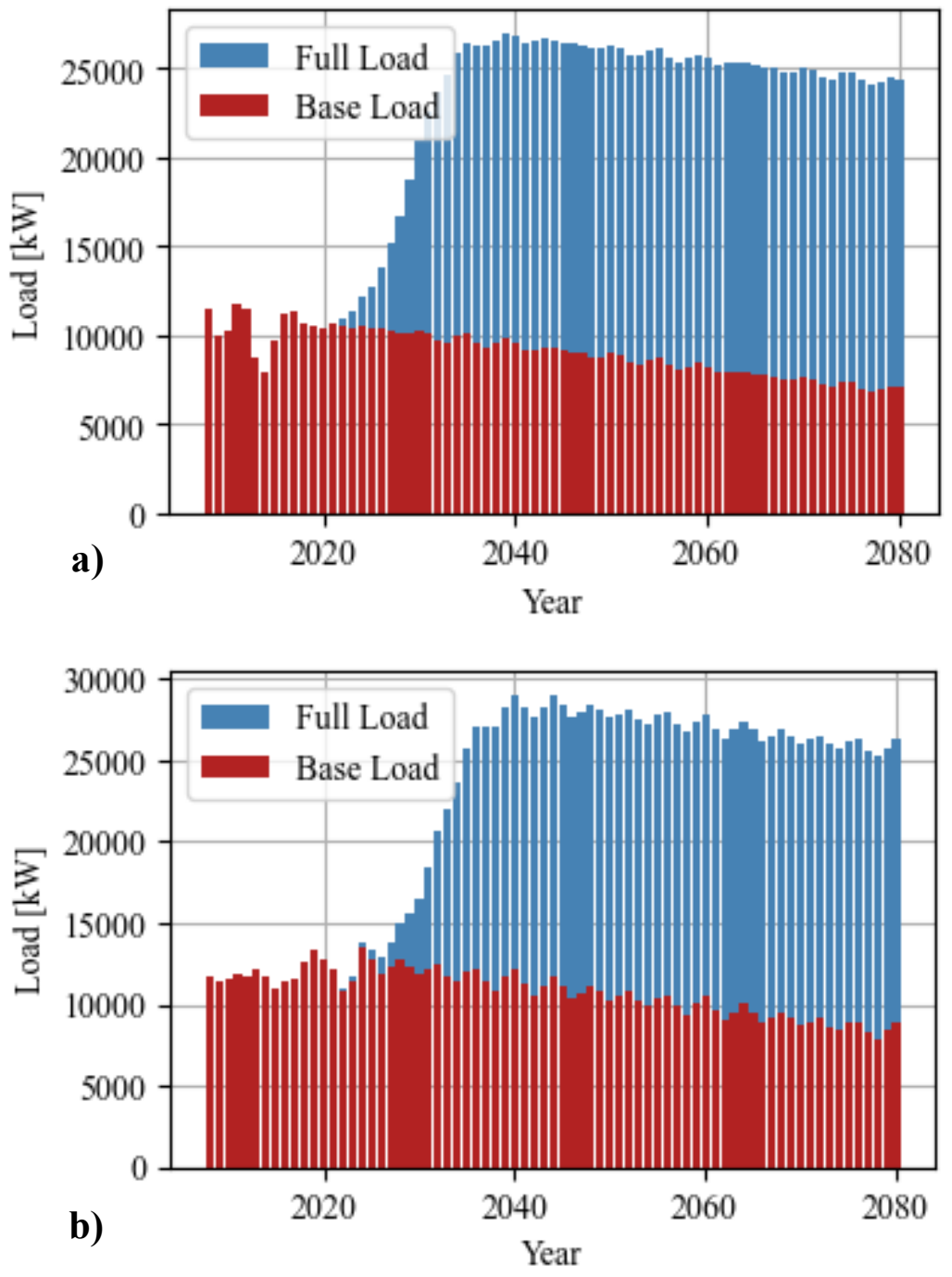

Fig. 17: Yearly averages for base load and full load, including EV charging, for a) F1 and b) F2 feeders in the case scenario's substation.

## *D. Single-Phase Lateral Conductor Temperature*

For the single-phase lateral scenario, the conductor temperature is determined as a function of projected underground temperature and load current using the thermal model in (18) from Section III. Plots of the conductor and underground temperatures are shown in Fig. 19 for a few years right after 2023 and the latter years up to 2080, which actually shows there is no substantial temperature difference expected between ground and conductor with the projected load for this single-phase lateral. The maximum expected conductor temperature ever to be reached is 37.37 °C, with an overall average temperature from 2023 to 2080 of 25.53 °C.

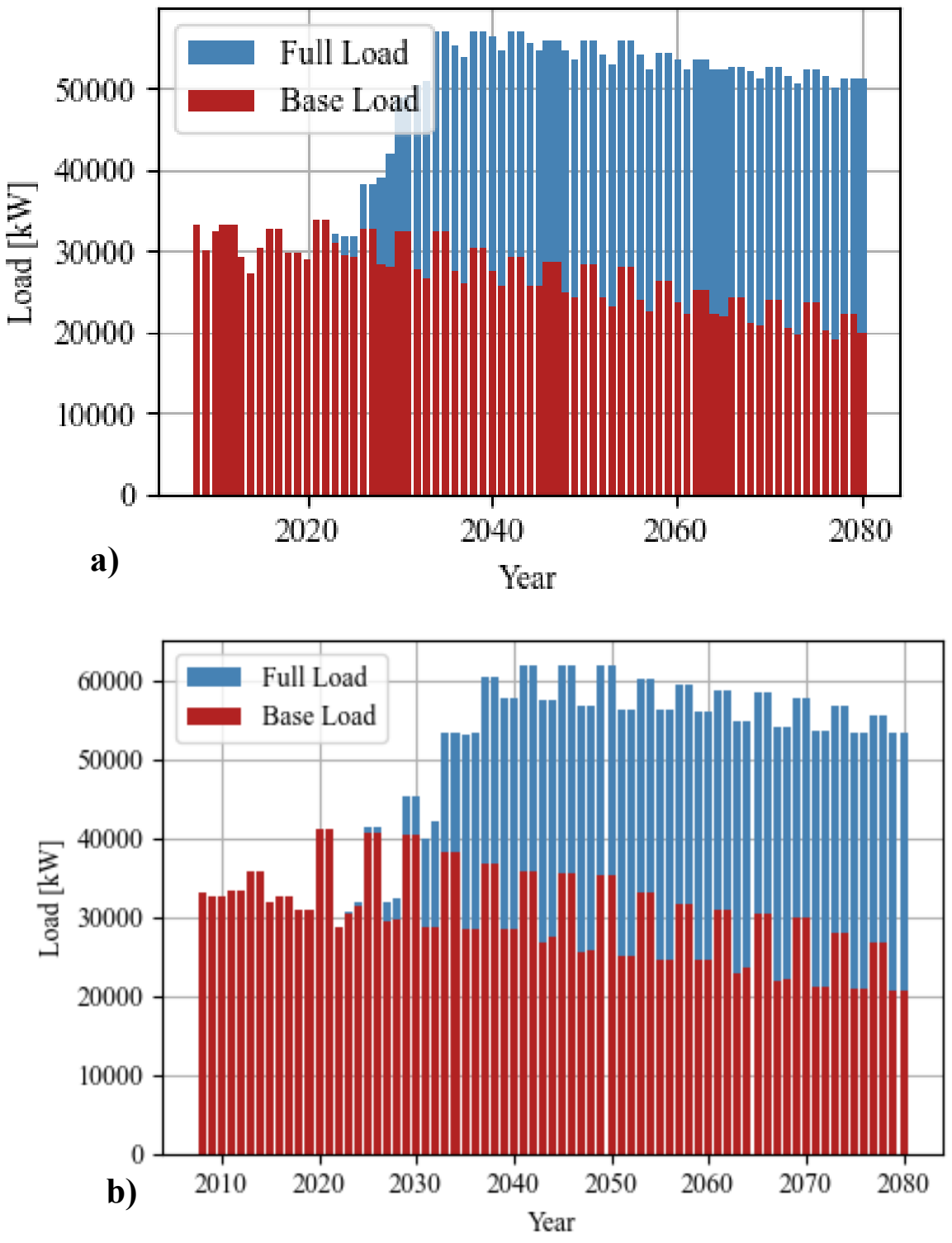

Fig. 18: Yearly maxima for base load and full load, including EV charging, for a) F1 and b) F2 feeders in the case scenario's substation.

## *E. Three-Phase Feeder Conductor Temperature*

For the three-phase main feeder scenario, the FCNN-based thermal model is used to project conductor temperature of F1 as a function of underground temperature and F1 load. Moreover, all other neighboring feeders, as shown in Fig. 11, are assumed to have the same load as F2, and this is also used as one of the FCNN model inputs. The resulting estimated temperature is plotted in Fig. 20, similar to the temperature of the single-phase lateral scenario. In this case, however, the temperature difference between conductor and ground is substantially more pronounced, and the maximum and average conductor temperature resulted being 183.12 °C and 63.76 °C, respectively. The maximum recommended temperature of the conductor in this three-phase feeder is only 105 °C, represented by the red dashed line in Fig. 20. Additionally, Fig. 21 displays a histogram that shows how the conductor temperature range increases with EV adoption, depicting the clear correlation and effect that EV chargers at the residential level can have on the main three-phase distribution feeders.

An important aspect to note in Fig. 20 is that the conductor temperature surpasses its recommended thermal limit substantially and quite often with this load projection including EV charging load. Therefore, while the overall average may be under this limit, indicating that the majority of the time the cable is at a relatively cool temperature, there are several time intervals where the cable remains at very hot temperatures that could begin to alter the cable’s properties. These conditions may cause permanent material changes to the components of the distribution cable. For example, copper material has shown to present recrystallization at temperatures as low as 130 °C, which causes permanent softening of the material, reducing its hardness [12], [39]. Moreover, while polymer-based insulating materials such as XLPE tend to be more resistant towards permanent changes at high temperatures, structural changes may occur that alter certain properties such as dielectric breakdown and tensile strength, when operating at temperatures higher than around 165°C [10], [11], [40]. Thus, while statistical thermal degradation estimates may predict a longer lifespan, exposing the cables to substantially higher temperatures than its ratings may increase chances of failure due to physical and chemical material effects as well.

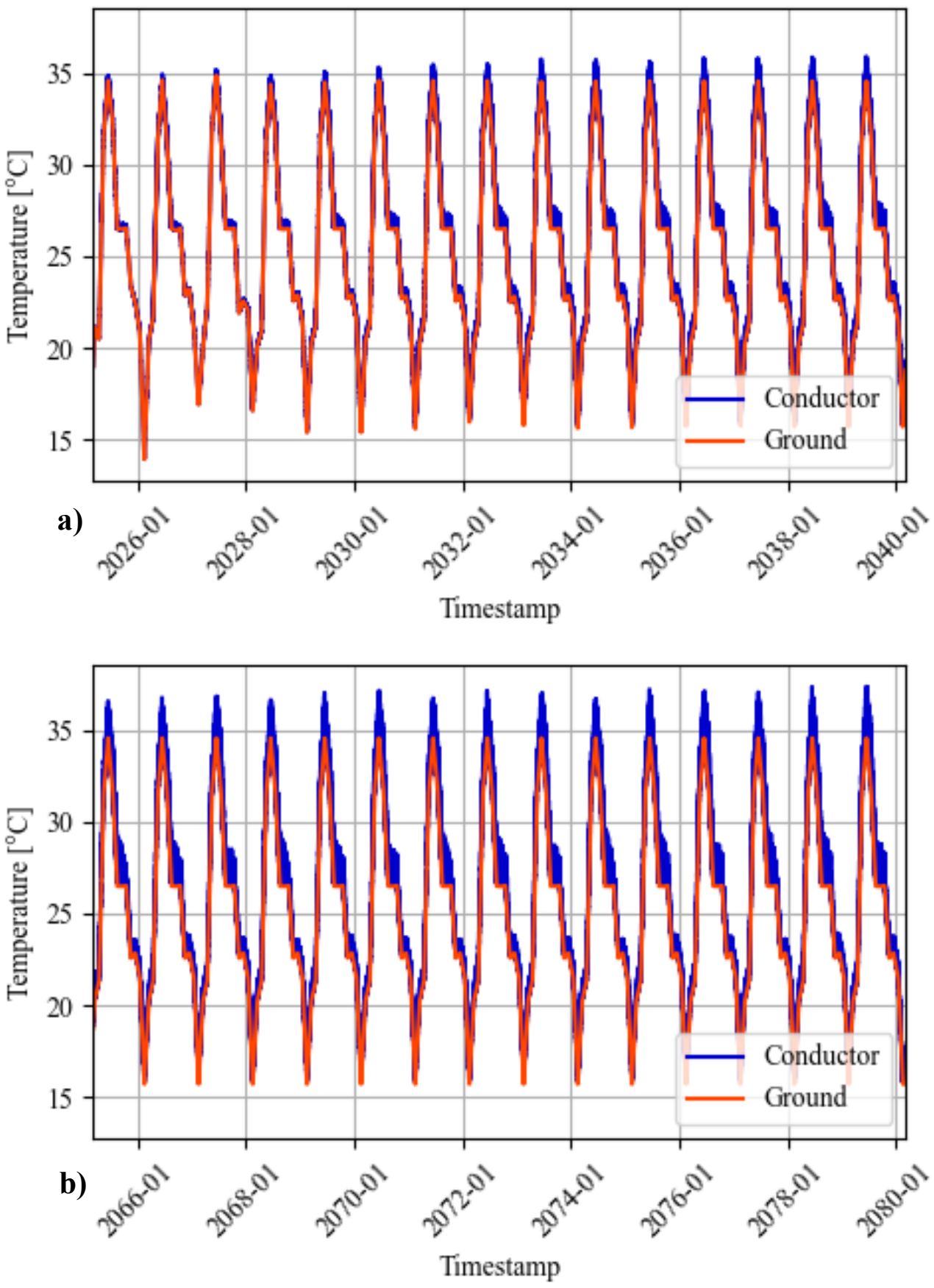

Fig. 19: Conductor temperature results for single-phase lateral scenario a) for the next 15 years, and b) for the last 15 years up to 2080.

Therefore, while the single-phase laterals may not present a considerable concern due to not serving a large enough number of customers that would require substantial load to heat up the cable, the three-phase main feeder will be expected to experience substantially more heating as it will serve a much larger number of customers, each with the potential of connecting an EV charger to their home.

## *F. Lifespan and Failure Probability Estimations*

Using the Arrhenius-Weibull model, the quantifiable life and failure probability for each cable can be obtained up to a certain year. For example, based on historical data, the quantifiable life and failure probability of the single-phase lateral and the three-phase main feeder F1, since their installation date around 2008 up to 2023, is given in TABLE VII. The quantifiable life refers to the number of years that have to elapse at the current average temperature to reach a failure probability of 63.2%, at which the cable is recommended to be replaced [10]. However, if the future average temperature increases, then this quantifiable life will decrease when the calculation is performed at a future year.

Now the computation of quantifiable life and failure probability is carried out for both scenarios up to 2080 to see what the maximum estimated lifespan prediction can be with the projected load determined for each scenario. These results are summarized in TABLE VIII.

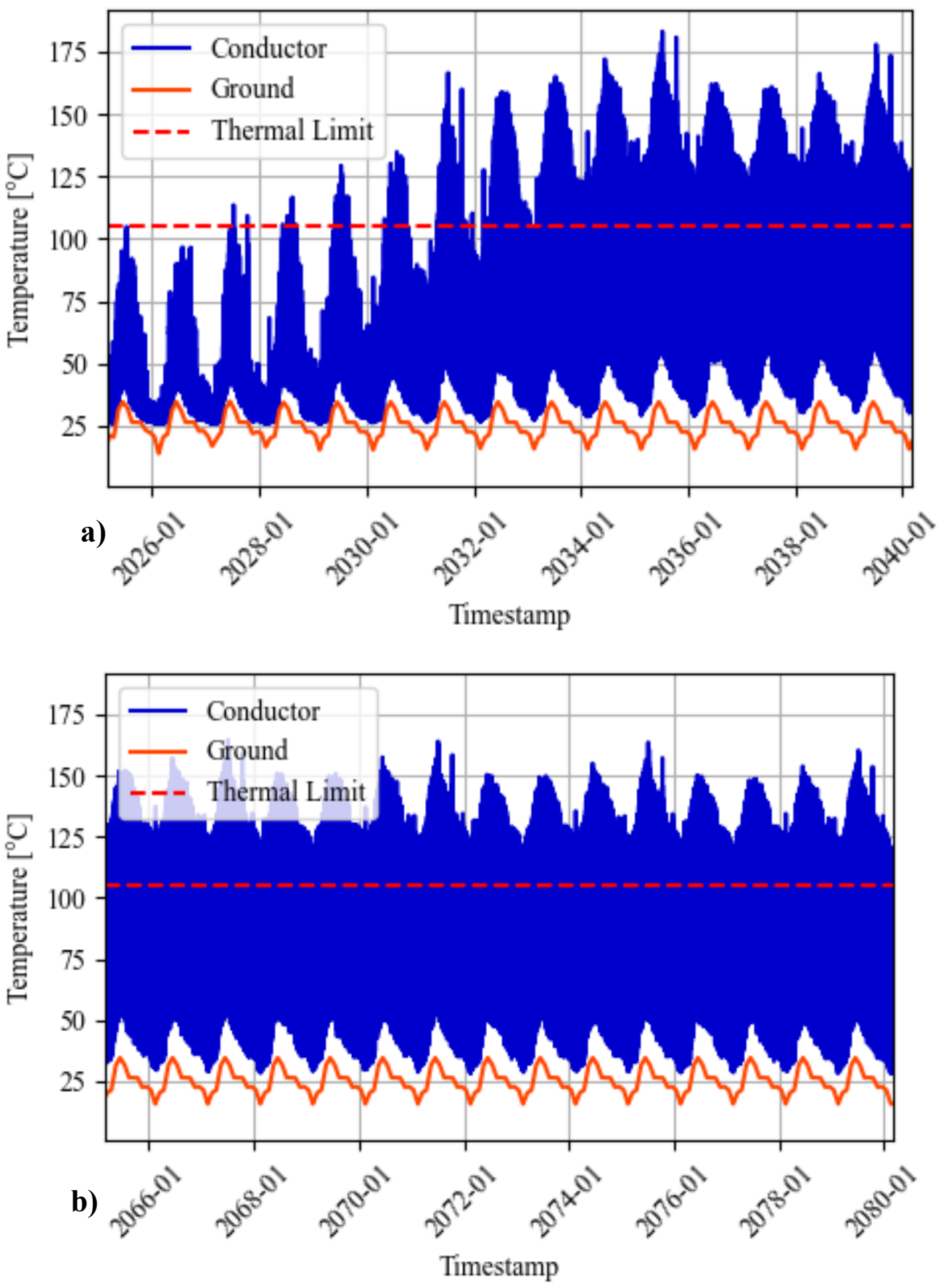

Fig. 20: Conductor temperature results for the three-phase main feeder scenario a) for the next 15 years and b) for the last 15 years up to 2080.

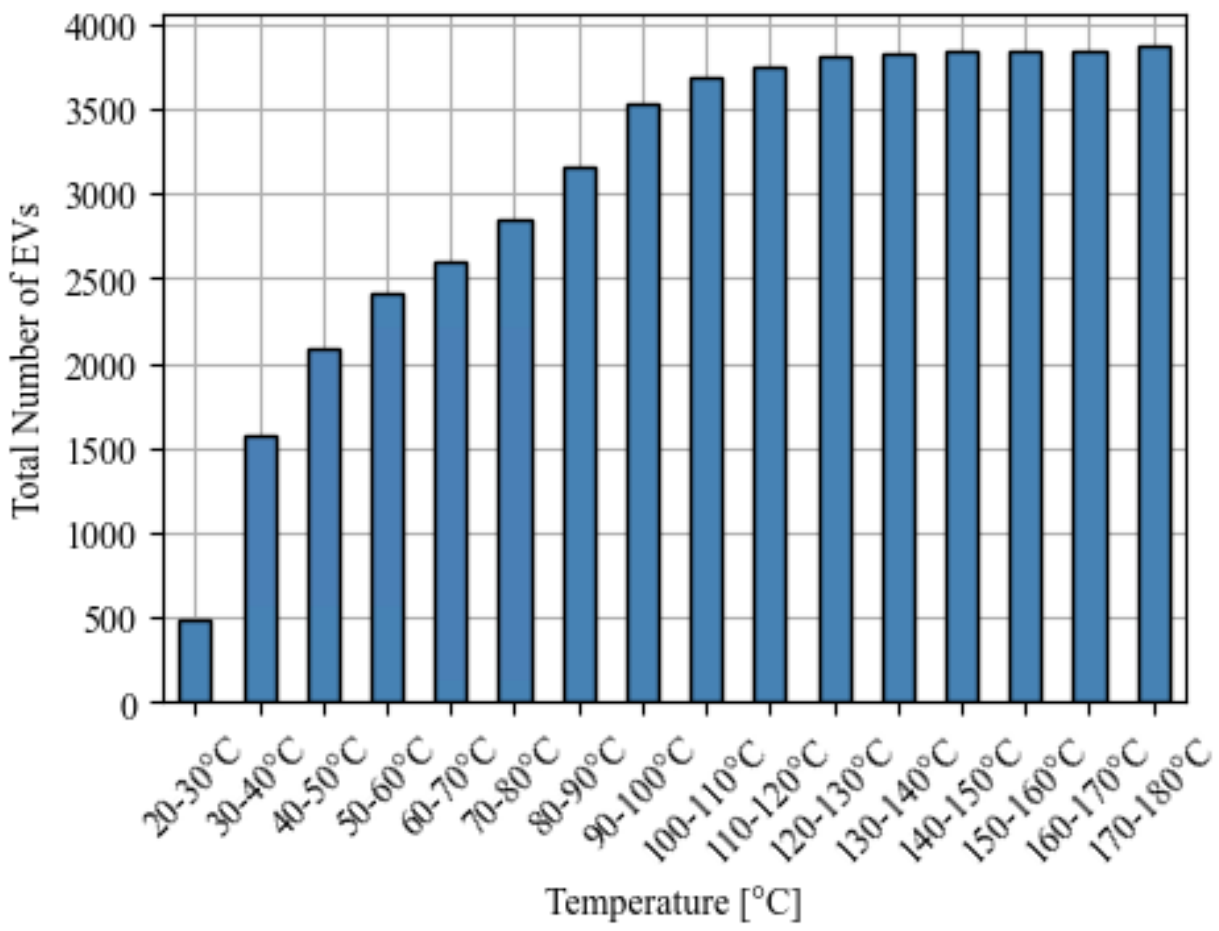

Fig. 21: Conductor temperature of 34.5 kV three-phase main feeder by Number of EVs in its service area.

As expected from the conductor temperature results of Fig. 19, the single-phase lateral does not experience a major reduction in expected lifespan by 2080, since the increased load of the lateral is not sufficient to significantly raise its conductor temperature. As a result, from the currently expected lifespan to the projected lifespan with the inclusion of EV charging load, the difference is less than half a year of life reduction. On the other hand, for the F1 main feeder, its life reduction is far greater, due to the large increment in load that the assumption of eventual maximum EV adoption signifies. In this case, the quantifiable life up to 2080 is reduced by about 13 years. Moreover, the lifetime of the main feeder cable by 2080 is expected to be surpassed by 19 years following the assumed load projections for F1 and F2. By this point, the cumulative failure probability is almost 79 %, which can be considered critical and must be replaced right away, and if possible, the cable should be replaced by 2061 to avoid the failure probability from increasing higher than 63.2 %. Nonetheless, the main feeder F1 is still expected to last longer than 50 years even under the worst-case scenario of assumed increased load.

TABLE VII: Quantifiable life and cable failure probability in 2023.

| Case Scenario | Quantifiable Life | Remaining Useful Lifetime | Cumulative Failure Probability |
| --- | --- | --- | --- |
| Single-Phase Lateral | 74.16 yrs | 59.15 yrs | 10.13% |
| Three-Phase Main Feeder F1 | 65.73 yrs | 50.73 yrs | 11.88% |

TABLE VIII: Quantifiable life and cable failure probability for both scenarios in 2080.

| Case Scenario | EV-Induced Lifetime Reduction | Quantifiable Life | Remaining Useful Lifetime | Cumulative Failure Probability |
| --- | --- | --- | --- | --- |
| Single-Phase Lateral | 0.48 yrs | 73.68 yrs | 1.63 yrs | 62.06 % |
| Three-Phase Main Feeder F1 | 12.98 yrs | 52.75 yrs | -19.3 yrs | 78.72 % |

It is important to consider, however, that even though the cable is still expected to last longer than 50 years, the conductor temperature will surpass its recommended limit quite often, and that other types of degradation and physical changes may occur when experiencing these higher temperatures [12]. By this point, if the EV adoption trends of Fig. 16 were to occur, then circuit and substation reconfigurations should occur in the area instead, to try to keep the load under the recommended limit of 30 MVA, effectively avoiding extremely high conductor temperatures for F1.

## V. CONCLUSIONS

This study investigated the thermal degradation and remaining useful life of distribution-level underground power cables under varying levels of electric vehicle adoption, utilizing historical load and EV metering data from a 34.5 kV distribution substation in CenterPoint Energy’s territory within the greater Houston area. Load projections were estimated using a combination of base load trends as well as S-curve projections of EV adoption numbers, assuming a realistic EV charging load determined using state estimation, which was based on the peak load data reported on branches with different numbers of EV meters and non-EV meters. These load projections revealed that the addition of EV charging demand significantly alters overall load profiles, potentially pushing feeders beyond planned limits. Moreover, an Arrhenius-Weibull cable degradation statistical model was used to assess cable lifespans under projected cable temperature conditions determined as a function of the projected load and underground temperature data.

The results of this statistical cable degradation model revealed sharply contrasting impacts depending on the section of the feeder being studied. These results can be summarized as follows:

- **Single-Phase Lateral Cables:** These cables demonstrated robust resilience to the projected load increases. Modeling indicated a maximum expected conductor temperature of only 37.37 °C and a long-term average of 25.53 °C for these single-phase lateral cables. As a result, the EV-induced lifetime reduction in these cables is expected to be practically negligible, only at 0.48 years of lifetime reduction, leaving an expected remaining quantifiable life of around 73.7 years based on its current and projected load.
- **Three-Phase Main Feeders:** Carrying the aggregated EV charging load of thousands of customers from over one hundred laterals, these primary distribution feeders are expected to face severe thermal degradation when assuming maximum EV adoption. The models predict maximum conductor temperatures surging as high as 183.12 °C, vastly exceeding the recommended 105 °C thermal limit for this type of TRXLP underground cable. This extreme thermal stress is expected to reduce the quantifiable lifespan of the main feeder by almost 13 years, reaching a critical cumulative failure probability of 78.7% by 2080. Moreover, experiencing multiple and possibly prolonged periods of time operating at temperatures higher than 130 °C can begin to cause irreversible physical alterations to the cable materials, yielding other types of physical and chemical degradation that may cause premature failure.

Based on these quantified degradation projections, heavily loaded three-phase main feeders experiencing similar EV adoption trends would require proactive replacement after around 53 years of service to prevent failure probabilities from exceeding the 63.2% threshold. Furthermore, because conductor temperatures are projected to frequently exceed recommended limits for prolonged periods, utilities must prioritize timely circuit and substation reconfigurations to ensure the feeders’ loads remain below 30 MVA, which is a typical substation planning design criterion. Such interventions are essential to prevent both statistical thermal aging and the physical and chemical material alterations that occur at elevated temperatures.

## VI. ACKNOWLEDGMENT

This work was in part supported by the U.S. Department of Energy Digitizing Utilities (Round 2) program. Moreover, the authors would also like to acknowledge Hong Ablack and Paul Mathew for their support in setting up the project, as well as data collection approval.